\documentclass[fleqn,usenatbib]{mnras}

\usepackage{newtxtext,newtxmath}

\usepackage[T1]{fontenc}

\usepackage{pdflscape}

\DeclareRobustCommand{\VAN}[3]{#2}
\let\VANthebibliography\thebibliography
\def\thebibliography{\DeclareRobustCommand{\VAN}[3]{##3}\VANthebibliography}

\usepackage{graphicx}	
\usepackage{amsmath}	

\title[Turbulence in Molecular Clouds]{On the turbulent nature of molecular clouds: physical scaling between cloud length and velocity total-power variables}

\author[Anorve-Zeferino et al.]{
G. A. Anorve-Zeferino,$^{1,2}$\thanks{E-mail: Alex.Anorve@protonmail.com}
A. Zeferino,$^{2}$
C. A. Anorve-Zeferino$^{2}$
and R. Lozano$^{2}$
\\	
$^{1}$École Polytechnique, Route de Saclay, Palaiseau F-91120, France\\
$^{2}$National Pedagogical University Unit 122, Acapulco, Mexico
}
	
\date{Accepted XXX. Received YYY; in original form ZZZ}

\pubyear{2015}

\begin{document}
\label{firstpage}
\pagerange{\pageref{firstpage}--\pageref{lastpage}}
\maketitle

\begin{abstract}
 We analyse the MWISP sample of 103517 molecular clouds with distinct morphologies, demi-spherical shape, filamentary morphology and irregular shape to find new correlations between a representative cloud length $D$ and its pth-order-total-power variables, $k_p$. The case of PPV datacubes that store the LOS velocity corresponds to the two-dimensional case. In the three-dimensional case, the pth-order-total-power has a definite physical meaning: for $p=2$, $k_p$ corresponds to twice the total kinetic energy, for $p=1$ to twice the total momentum and for $p=3$ to twice the kinetic energy flow and drag, all per unit mass. We  obtain a better analogue to the Larson $R-\sigma$ law. Our  method allows to handle any turbulent morphology with a metric that does not have a boundary or shape dependency. We find that both Kolmogorov and Burgers turbulence are present in molecular clouds affecting each other as multiplicative noise and we present a simple model to prove this. We find that the exponents of the correlation of $D$ with $k_p$ are between the theoretical limits $\approx 1+2/3$ and $\approx 2$ for $p=1$, $p=2$ and $p=3$. The difference of our work with other similar ones is that we derive our correlations only from the theory of turbulence without making any assumption. Because of that, our found correlations present a new picture of the turbulent state and physics of molecular clouds and to try to prove the Kolmogorov 4/5 law using the large MWISP sample as a laboratory.
\end{abstract}




\section{Introduction}\label{sec:sec1}

Molecular clouds are cold large amounts of gas with a hierarchical structure and with a varied chemical composition although they are mainly composed of H$_2$ and the second most abundant species is CO. They also have  a complex dynamics that indicates intrinsic turbulence. They are important objects of study per se given their complex formation, evolution, dissipation and the physical processes ongoing in them see e.g. \citet{Stewart2022,Clark2019,Harada2019,Smith2020,Orkisz2025}. Furthermore, their relation with the formation of stars and the regulation of their formation is one of the principal areas of research related to these intriguing objects \citet{Brucy2020,Brucy2023,Hennebelle2024}, see also \citet{Blake1987,Peretto2013,Andre2014}. One extremely important question is to determine the state of the turbulence in molecular clouds  and how turbulence regulates or affects star formation in molecular clouds as well as other physical processes like clump formation \citet{Marinho2001}; the emergence of temperature gradients \citet{Whitehouse2006,Tang2018}; chemistry \cite{Wang2023}; radiative transfer \citet{Boisse1990,Clark2012}  particularly since the distributions of the gas (density and velocity) in molecular clouds is entrained with ubiquitous turbulent motions that affect the chemistry; the formation and destruction of dust; and the influence in magnetic fields and  the propagation of Alfv\'en waves \citet{Hennebelle2019,Hennebelle2023} amongst other physical processes like the stirring of turbulence by flows and outflows, see \cite{Brunt2009,Anorve-Zeferino2016,Li2020}, as in the Antennae Galaxy and in the assembly of galaxies \citep{Powell2010,Gunawardhana2020}. Thus, turbulence has a major impact in the physics of molecular clouds, see \citet{Hennebelle2012}.

The main research objective of this Paper is to find a correlation between an analytical representative length $D$, or better said, a representative metric of the cloud maximum length, and an analytical variable related to the cloud total kinetic energy per unit mass and other similar variables related to the spectral power, like the total momentum per unit mass and the third-order-total-power, all summarised in a function of the velocity $k_p(u)$. If  molecular clouds are turbulent, it is  justified both physically and mathematically that the predictions of the pure theory of turbulence \emph{have} to hold, see \citet{Kolmogorov1991,Batchelor1949, Batchelor1951, Anorve-Zeferino2019,Anorve-Zeferino2023}. Differently, in an empirical manner, \citet{Larson1981} proposed for  a correlation between the cloud maximal length --converted in the more modern literature into an effective radius $R$  of a molecular cloud-- and the dispersion velocity $\sigma$. He found a power-law correlation of $R$ (abscissa) with $\sigma$ (ordinate) with an exponent of 0.38. However, much discussion exists in the literature regarding the origin of this empirical law:  its origin has not been explained clearly and it has been found, using better data \citep{Solomon1987} that the  exponent of the power-law correlation is 0.5 or close to 0.5, see also \citet{Heyer2004,Heyer2009}.

However, several  important questions are ubiquitous regarding the interpretation of the Larson $R-\sigma$ law as a diagnostic tool of turbulence: Why the dispersion velocity $\sigma$ was used for finding the  empirical correlation? What relation has $\sigma$ with turbulence if any? Why not use another physical variable with a clear physical or mathematical meaning directly from the turbulence theory? Besides frequent statements that the correlation indicates turbulence or it is related with turbulence are not sound for three reasons: (1) the velocity dispersion was used and not a variable coming from turbulence theory or at least it has not been theoretically explained how is that a $R$--$\sigma$  correlation indicates turbulence\footnote{The power-law trend of the law does not necessarily indicates turbulence} (2) there is a misinterpretation that $\sigma$ is related to the second-order Kolmogorov structure function and (3) the mathematical simplifications to try to prove (2) give results that are not conclusive.  In this Paper also we will try to provide a mathematical-physics discussion of these questions and give a satisfactory explanation of the physical meaning and implications of the \citet{Larson1981} $R-\sigma$ correlation.

Nevertheless, following previous works \cite[see e.g.][]{Brunt2004,Brunt2009,Heyer2004,Heyer2009}, our main objective is to find a correlation with motivation in our recent exact universal properties of structure functions that we presented in \citet[][herefafter Paper I and Paper II]{Anorve-Zeferino2019,Anorve-Zeferino2023}:  refer to \citet{Kolmogorov1991,Batchelor1949,Batchelor1951} for the fundamental works in which our theory and findings are based. This means that unlike elsewhere we will not use any mathematical simplifications, we will just adhere strictly to universal properties predicted by the theory of turbulence. 

In this Paper, we present from the pure theory of turbulence without any modification or assumption a new correlation between a representative radius or length of a cloud $D$ and a quantity related to its total momentum per unit mass, total kinetic energy per unit mas  and the third-total-power through a universal function  $k_p(u)$. There are fundamental reasons to look for such correlation and this is explained in Section \ref{sec:sec3}. For the previous purpose we will use the p-th order transverse structure function of a cloud projected in the plane of the sky --see figure 5 in \citet{Anorve-Zeferino2009}-- which is given by

\begin{equation}
	S_p(\delta {\bf r})=\left<|u({\bf r})-u({\bf r}+\delta {\bf r})|^p\right> \label{eq:eqSp}
\end{equation}

\noindent where $u$ is the LOS centroid velocity, ${\bf r}$ the position vector and $\delta {\bf r}$ the displacement vector and $<\,>$ indicates the ensemble average operator. Since this operator is complex in nature, see Paper II, in general good mathematical advise is not to take out the exponent $p$ of the ensemble average operator $<\,>$, because stating that $S_p=<|u(\vec{\bf r}) - u(\vec{\bf r}+\delta \vec{\bf r})|^p>= <|u(\vec{\bf r}) - u(\vec{\bf r}+\delta \vec{\bf r}|)>^p$ --particularly with a squared or  cubic exponent-- is a first  principles contradiction. Nevertheless, such a simplification has been used in the literature to support empirical or theoretical claims of indication of turbulence in molecular clouds or turbulence scaling laws. The previous mathematical simplification produce large errors on the ensemble average calculation and leads  to spurious scaling laws since this procedure is similar to stating that$\int (a+bx)^2 {\rm d}x= [\int(a+bx){\rm d} x]^2$ or that $\int f(x)^p {\rm d}x=[\int f(x){\rm d}x]^p$, a relationship that holds rarely in exceptional cases in analysis like in the case of a finite square function $s(x)$ with base $b_0=1$ and height $h_0=1$: $\int_{-1/2}^{1/2} s(x)^2 {\rm d}x=[\int_{-1/2}^{1/2} s(x) {\rm d}x]^2$; thence, extreme caution must be exerted when simplifying the equations for the ensemble average; however, sometimes, in turbulence theory the need to find scaling relations to avoid to calculate the higher order structure functions directly has conducted to mathematical missteps and scaling laws that are not physically nor mathematically justified in the strict sense. We remark this because the relation of the Larson law with turbulence has  been tried to be explained using such faux pas. Here, we will interpret the Larson $R-\sigma$ law using our first principles approach.

The Paper is organised as follows. In Section \ref{sec:sec2} we present the datasets and the morphology of molecular clouds that are part of the MWISP sample to try to test our theory: (demi-) spherical clouds, filamentary clouds and irregularly shaped clouds. In Section \ref{sec:sec3} we will present a mathematical background and framework needed to understand how turbulence theory predicts correlations between $D$ and $k_p(u)$. In Section \ref{sec:sec4} we present the new physically and mathematically exact correlations that we have found and also explain their implications for the state of the turbulence in molecular clouds. In this Section we construct  a mathematical model that re-derives Larson's law and also we discuss its limitations. In Section \ref{sec:sec5} we compare our correlation with that of \citet{Larson1981} and also explain, with statistical mechanics arguments the physical implications of the \citet{Larson1981} correlations and give a sound interpretation of it based on sound physical principles. In Section \ref{sec:sec6} we present our conclusions.

\section{The data} \label{sec:sec2}

We use the MWISP data catalogue of molecular clouds since this catalogue is vast and thus it is ideal to test our theoretical correlations $D-k_p(u)$. The MWISP catalogue contains 103517 molecular clouds with all morphologies, a few are demi-spherical but others are filamentary others have  lobes or have irregular morphologies. Indeed, \citet{Yuang2021} classified  molecular clouds in the MWISP database as filamentary, non-filamentary and non-resolved. They determined that the filaments contribute the most to the $^{12}$CO flux. 

The MWISP catalogue (The Milky Way Imaging Scroll Painting Catalogue) contains the measured $^{12}$CO,  $^{13}$CO , C$^{18}$O $J=1-0$ LOS velocities of 103517 clouds along the northern Galactic plane, covering a Galactic longitude between 9.75$^\circ$--229.75$^\circ$ and the Galactic latitude of $|b|\le 5^\circ.25$ \citep{Su2019,Yang2026}. This data was measured with the 13.7 m millimetre-wavelength telescope of the Purple Mountain Observatory with a bandwidth of 1 GHz, see \citet{Su2019}. The data has moderate resolution of approximately 50 arcseconds. The velocity separation is  $\approx 0.16$ km s$^{-1}$ because  of the spectral resolution of  61 kHz  at 115 GHz \citet{Su2019,Yang2026}.   The survey it is the most sensitive of its kind as the equivalent 3$\sigma$ sensitivity in $^{12}$CO luminosity is approximately 0.23 K km  s$^{-1}$.

The Milky Way Imaging Scroll Painting (MWISP) survey performed high-sensitivity, multiline spectroscopy with a half-power beam width (HPBW) of $\sim 49''\text{--}51''$. The target region spans a wide sky coverage of $2310\text{ deg}^2$, mapped across 9,240 sky cell units using an On-The-Fly (OTF) scanning scheme to ensure uniform and full sampling. Each cell unit covers an area of $30'\times 30'$. All measurements were conducted using the Superconducting Spectroscopy Array Receiver (SSAR), which features a sideband-separating mixer array in its front end, an intermediate frequency (IF) chain, and an array of Fast Fourier Transform (FFT) spectrometers with 16,384 channels.

The survey scans were synthesised into 3D data cubes. In the $l\text{--}b$ plane, each voxel has a spatial size of $30''\times 30''$, with a velocity channel width of $\sim 0.16\text{ km s}^{-1}$ along the velocity axis. The total velocity coverage is exceptionally broad at $\sim 2600\text{ km s}^{-1}$, well exceeding the expected range for Galactic CO emission. The typical noise levels are $\approx 0.5\text{ K}$ for the $^{12}\text{CO}$ line and $\approx 0.3\text{ K}$ for both the $^{13}\text{CO}$ and $\text{C}^{18}\text{O}$ lines \citep{Su2019, Yang2026}.

To isolate true astrophysical signals, a geometric vertical-horizontal-diagonal criterion was applied, which works particularly well for $^{12}\text{CO}$ emission. Several thresholds were established for determining significant signals in flux, intensity, and spectra \citep[see][]{Yang2026}. Specifically, the velocity shift thresholds used to identify extreme outliers are $-0.009\text{ km s}^{-1}$ and $0.11\text{ km s}^{-1}$, which were calibrated against the reference source L134N using measurements carried out from 2013 to 2021.

According to preliminary results of the MWISP survey \cite{Su2019}  the most distant $^{12}$CO gas in the first quadrant of the galaxy is described by a line of sight radial velocity of $V_{\rm LSR}=-1.57\times l + 4.34$ km s$^{-1}$ \citep{Su2019}. The distances to molecular clouds in the sample located in the second quadrant. of the galaxy vary from $\approx 200$--2600 pc. However, in the Milky Way, there are even more distant clouds detected in the MWISP sample; nevertheless the $^{12}$CO emission in the outskirts tends to be weak and identifying significant kinematics and clouds requires specialised data processing techniques. The reported cloud maximum diameter is between 2$^\circ$--5$^\circ$. For images of the characteristic morphologies of our analysed molecular clouds see figure 3 and figure A4 in \citet{Yuang2021} which shows that the non-filamentary clouds range from demi-spherical, to oblate to clouds with lobules at the sides. The filaments can have irregular morphologies, twisted elongated morphologies (in projection)  and can also display lobules along their length. 

\begin{figure}
	\includegraphics[width=0.8\columnwidth]{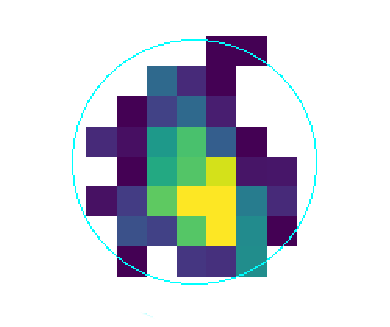}
	\includegraphics[width=0.8\columnwidth]{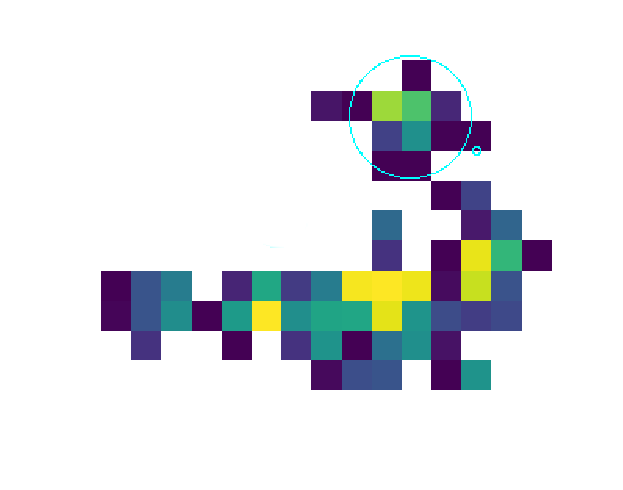}\\
		\includegraphics[width=0.8\columnwidth]{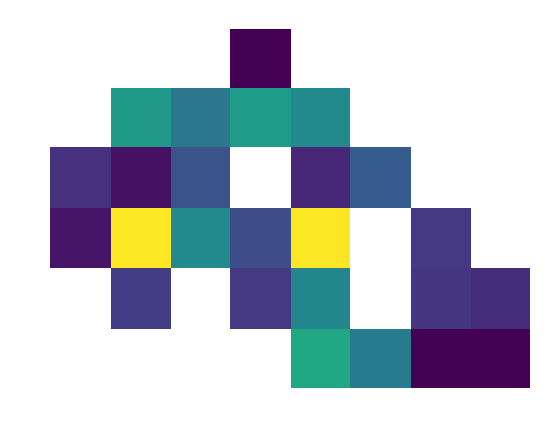}

	\caption{The Figure tries to exemplify the morphologies of the clouds of the catalogue that we will analyse. The three figures show actual molecular clouds in the MWISP  catalogue. At the top, a demi-spherical cloud is presented, a blue circle approximately encloses its area. In the middle panel we present a filamentary cloud and at the bottom panel an irregular cloud.}
	\label{fig:fig1}
\end{figure}

In Figure \ref{fig:fig1} we present characteristic morphologies of the molecular clouds in the MWISP catalogue that we will analyse. One can see that the morphologies are varied and are as classified by \citet{Yuang2021}: non-filamentary (demi-spherical), filamentary and non-resolved (irregular).

In the next section we present the Equations and methodology to find the correlation between a representative length obtained from the theory of turbulence developed in \citet{Anorve-Zeferino2023} with twice the total-power (total kinetic energy per unit mass, $p$=2), twice the first-order-total power (total momentum per unit mass, $p=1$) and also the third-order total power because of its relation with the third order-structure function that comes from the momentum equation of the Navier-Stokes relation and that measures the mean rate of energy transfer between scales, i.e. the direction of the energy flow. The second-order structure functions quantifies and qualifies the Kolmogorov energy cascade through the exponent of the inertial range. 

Notably, our analysis methodology allows to obtain correlations between a representative length of the cloud and the total power (momentum, kinetic energy and third-order-total-power) and  other variants of the total power with exponent $p$ in the positive reals for any morphology of the clouds not only for spherical or demi-spherical clouds. Furthermore, our methodology comes only from the theory of turbulence and Kolmogorov structure functions without any foreign assumption. Our formulae used for the statistical analysis, are presented in the next section and they are formally proven, see Paper II.  Since our formulae are mathematically exact, we will try to find if they are physically representative to test our theory.\footnote{We elaborated more than one formal mathematical proof for every formulae} An advantage of our method is that one does not need to fit circumferences to estimate the radius of clouds that are not spherical like filamentary clouds, methodology that conducts to errors in the searched correlations.

\section{Methods: theoretical framework} \label{sec:sec3}

In \citet{Anorve-Zeferino2019,Anorve-Zeferino2023},  (Paper I and Paper II), we presented a rigorous theory for the Kolmogorov structure functions calculation. We considered projection effects, see figure 5 in \citet{Anorve-Zeferino2009}. We resume here only the relevant equations needed to try to find a purely theoretical correlation between a representative distance and the total momentum per unit mass, the total kinetic energy per unit mass and other higher order functions  of the total-power related to the power spectrum through generalisations of the Parseval theorem, see \cite{Champeney1973}.

In Paper II we found that all Kolmogorov structure functions of real positive order $p$ converge absolutely, after normalisation, to 1, exactly after a  a separation distance $\delta r=D$ where $D$ is given by

\begin{equation}
D=\left\lceil \max\left[ \{ [(x_j-x_i) 2+(y_j-y_i) 2]^{(1/2)}\}_{(i,j)\in\Omega_{0}}\right] \right\rceil
\end{equation}

\noindent which corresponds to the maximum of the Eulerian/Cartesian metrics between non-vanishing pairs of velocities $j$ and $i$ in the domain $\Omega$ of the flow. The symbols $\lceil\,\rceil$ represent the ceil operator. This formula is exact for the MUSE data that we analysed in Papers I and II; however, for more general data the formula is:

\begin{equation}
	D = \left\{ 
	\begin{array}{ll}
		\left\lceil \max\left[ \{ [(x_j-x_i) 2+(y_j-y_i) 2]^{(1/2)}\}_{(i,j)\in\Omega_{!0}}\right] \right\rceil\text{if } .f \le c \\
		\left\lceil \max\left[ \{ [(x_j-x_i) 2+(y_j-y_i) 2]^{(1/2)}\}_{(i,j)\in\Omega_{!0}}\right] \right\rceil +1\\ \text{if } .f > c
	\end{array}
	\right.\label{eq:eqD2D}
\end{equation} 

\noindent where $c=1-1/\sqrt{2}$  and $1/\sqrt{2}$ is the half  length of the diagonal of a pixel of the databox  in pixel units, i.e. for PPV datacubes (2D case). The variable .f indicates the decimal fraction of $D$. This formula provides the characteristic distance $D$ for any cloud regardless of its shape: spherical, elliptical, elongated, filamentary, irregular, etc.. Notice that for a spherical cloud $D$ is equal to the diameter of the cloud. Equation $D$ comes from first mathematical principles and of our analysis of arbitrary turbulent geometries; thence, it works for any turbulent distribution (geometrical configurations) not only clouds, for instance, in the 3D case for a cubic box simulation of turbulence $D$ is equal to the major diagonal of the cubic box. It also works for highly irregular shapes. Thus, the representative turbulent distance is given by $D$ which is a maximal distance analogue to the diameter in the case of a sphere. In the three-dimensional case $D$ is given by

\begin{equation}
	D = \left\{ 
	\begin{array}{ll}
		\left\lceil \max\left[ \{ [(x_j-x_i) 2+(y_j-y_i) 2+(z_j-zi)^2]^{(1/2)} \}_{(i,j)\in\Omega_{!0}}\right] \right\rceil \\ \text{if } .f \le c \\
		\left\lceil \max\left[ \{ [(x_j-x_i) 2+(y_j-y_i) 2+(z_j-zi)^2]^{(1/2)}\}_{(i,j)\in\Omega_{!0}}\right] \right\rceil \\+1\\  \text{if } .f > c
	\end{array}
	\right.\label{eq:eqD3D}
\end{equation}

\noindent where this time $c=1-\sqrt{3}/2$ where $\sqrt{3}/2$ is half the length of the diagonal of a cubic pixel in a 3D databox as in the case of high resolution simulations.

Now, in Paper II we demonstrated that at the distance $D$, the p-th order Kolmogorov structure functions take exactly the value $k_p(u)$ given by 

\begin{equation}
	k_p=2\sum_\Omega |u(i,j,k)|^p \label{eq:eqkp3D}
\end{equation}

\noindent for three-dimensional data and

\begin{equation}
	k_p=2\sum_\Omega |u(i,j)|^p \label{eq:eqkp2D}
\end{equation}

\noindent for two-dimensional data. These formulae  are product of a rigorous mathematical analysis of the discrete pixelated geometry of arbitrary turbulence morphologies found in PPV datacubes and also in turbulence simulations. For $p=2$, in the three-dimensional case  $k_p$ represents two times the kinetic energy per unit mass. In the two-dimensional case it represents the total power in the cloud or turbulent astrophysical object or simulation. Thus, two of these equations (\ref{eq:eqD2D}) or (\ref{eq:eqD3D}), and (\ref{eq:eqkp3D}) or (\ref{eq:eqkp2D}) is all that one needs to find a truthful correlation between new fundamental cardinal turbulent parameters of a cloud or any other object according to the theory of turbulence, see \cite{Kolmogorov1991,Batchelor1949,Batchelor1951}. These formulae are also valid also for Earth-bounded turbulence: the previous equations express  universal properties of structure functions, they come from first  mathematical principles and derivations without any simplification further than the \cite{Kolmogorov1991} theory, see also \citet{Batchelor1949,Batchelor1951}.

Notice that the pure theory of turbulence without any other assumption or hypothesis predicts the aforementioned connection/relationship between $D$ and $k_p$. At $\delta r=D$ the p-th order Kolmogorov structure function always takes the value $k_p$. This is a fundamental relation that comes from first principles and a rigorous morphology mathematical analysis using discrete geometry and computational geometry. Now, the relevant question is: If $D$ and $k_p$ are fundamentally related and $k_p$ is the maximum value that the p-th order Kolmogorov structure function can take, is there  also a statistical relation amongst them for real molecular clouds or other objects, not only an analytical relationship? By "statistical relation" we mean a correlation as in the \citet{Larson1981} $R-\sigma$ law. We will perform  regression to try to find such correlation between $D$ and $k_p$ to find the truthful real relationship between these important variables of the pure turbulence theory that will lead us to analyse the state of turbulence in a very large sample of molecular clouds, and to find new theoretically justified  correlations, that we esteem, will be more complex than what the Larson Law really implies (specially after $D$ is transformed to pc, i.e. to the variable $d$) since they will be truthful descriptive correlations of the nature of turbulence in molecular clouds that stem only from the theory of turbulence with any simplification.

\section{Results}\label{sec:sec4}

Initially, we present the raw, unfiltered statistical correlations—a choice whose justification will become evident when evaluating the plane-gradient-removed metric $k_{p,{\rm f}}$ against the intrinsic physical scale of the molecular clouds $D$.

\begin{figure*}
	\includegraphics[width=8.85cm]{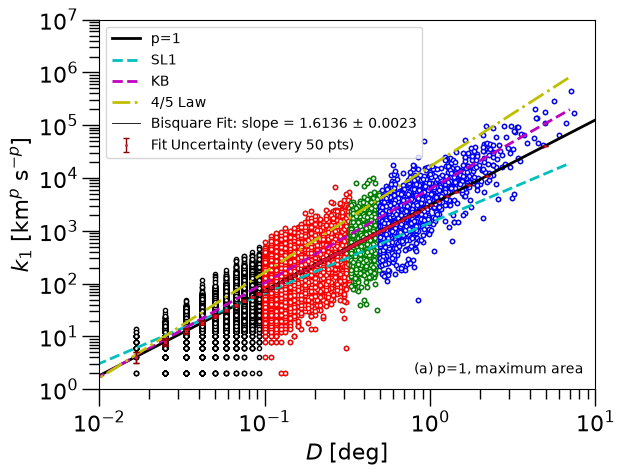}
	\includegraphics[width=8.85cm]{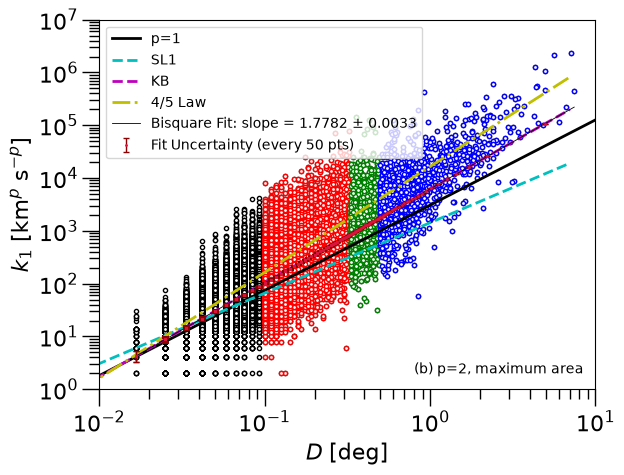}
	\includegraphics[width=8.85cm]{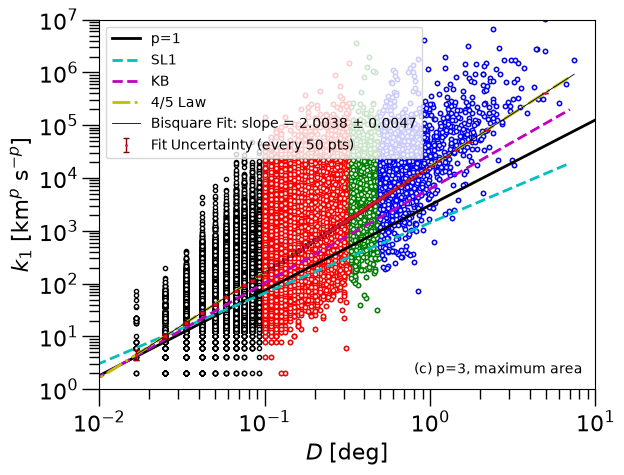}
	\includegraphics[width=8.85cm]{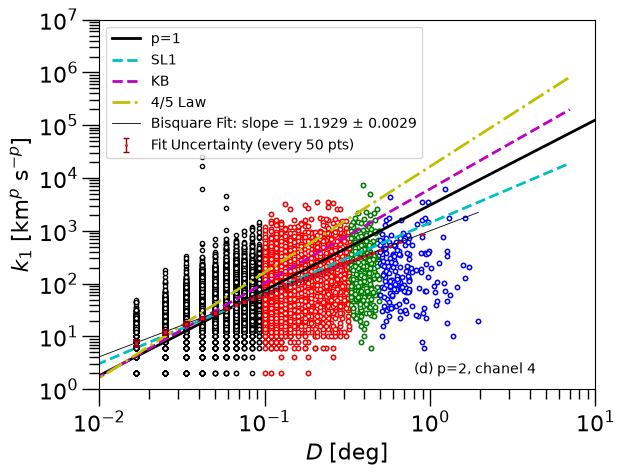}

	\caption{Correlations between the representative distance $D$ in degrees and $k_p(u)$. The first panel corresponds to $p=1$ (twice the total momentum per unit mass); the second panel to $p=2$ (twice the total kinetic energy per unit mass); the third panel to twice the third-order-total-power. All these panels consider the maximum cloud area of the individual clouds. The fourth panel also corresponds to $p=2$ but the cloud area is limited as observed in channel 4 and it does not corresponds to the maximum length $D$. The best fitting line is shown as a black line with crimson error bars. For comparison, in each plot we also include all the regression lines for $p=1$, $p=2 $ and $p=3$ labelled as $p=1$, KB (hybrid Kolmogorov-Burgers turbulence) and (Kolmogorov) 4/5 law, to which the exponents for the regression lines correspond.Because of this reason, the best fitted bisquare line (thin black line with crimson error bars) overlaps the line labelled as $p=1$ in the first panel (thick black line). We also included for comparison a regression line with the approximate exponent for the transverse structure function of \citet{She1994} for $p=1$, which has been labelled as SL1. }
	\label{fig:fig2}
\end{figure*}

Notice that the abscissae of the plots in Figure \ref{fig:fig2} are expressed in angular units (degrees), setting the slope dimensions to $\text{km}^p\,\text{s}^{-p}\,\text{deg}^{-1}$ and precluding a direct physical size comparison. However, because the physical cloud size is governed by the projective transformation $d= \mathcal{R} D'$ [where the prime denotes conversion of $D$ to radians; see also Figure 5 in \citet{Anorve-Zeferino2009}], a rigorous analytical relationship exists. This mapping will allow us to account for the exponent $a$ when transforming the angular distributions shown in Figure \ref{fig:fig2} into physical distributions with abscissa $d$ (size in pc) with exponent $a'$. Because Galactic distance dispersion is inherently present across the survey, this coordinate transformation yields a statistical framework richer  and more complex than the classical Larson $R\text{-}\sigma$ relation. Consequently, we explicitly derive physical cloud sizes from $D$ to quantify the exact form and dispersion of the scaling relations in parsecs.

\begin{table*}
	\centering
	\caption{Fitting parameters of the best fitting line to the swarm of molecular clouds in $D-k_p(u)$ space. $p$ is the order of the Kolmogorov structure function, $A$ is the coefficient of the fitted power-law and $\alpha$ is the exponent of such power-law. The multiple correlation coefficient is $R^2$. The 95\% confidence bounds of the parameter A$_D$ and $a$ of the power law are I$_{A_D}$ and I$_a$. } 
	
	\begin{tabular}{lccccc} 
		\hline
		$p$ & $A_D$ [km$^p$ s$^{-p}$] & $a$ &  $R^2$&I$_{A_D}$&I$_a$\\
		\hline
		1 & 3.4870& 1.6136 & 0.8351&[3.482,3.492]&[1.6090,1.618]]\\
		2 & 3.7936& 1.7782 & 0.7574&[3.7860,3.801],&[1.7720,1.7850]\\
		3 & 4.21989& 2.0038 & 0.6770&[3.2080,4.2290]&[1.9940,2.0130]\\
		\hline
	\end{tabular}\label{tab:tab1}
\end{table*}

\begin{figure*}
	\includegraphics[width=14cm]{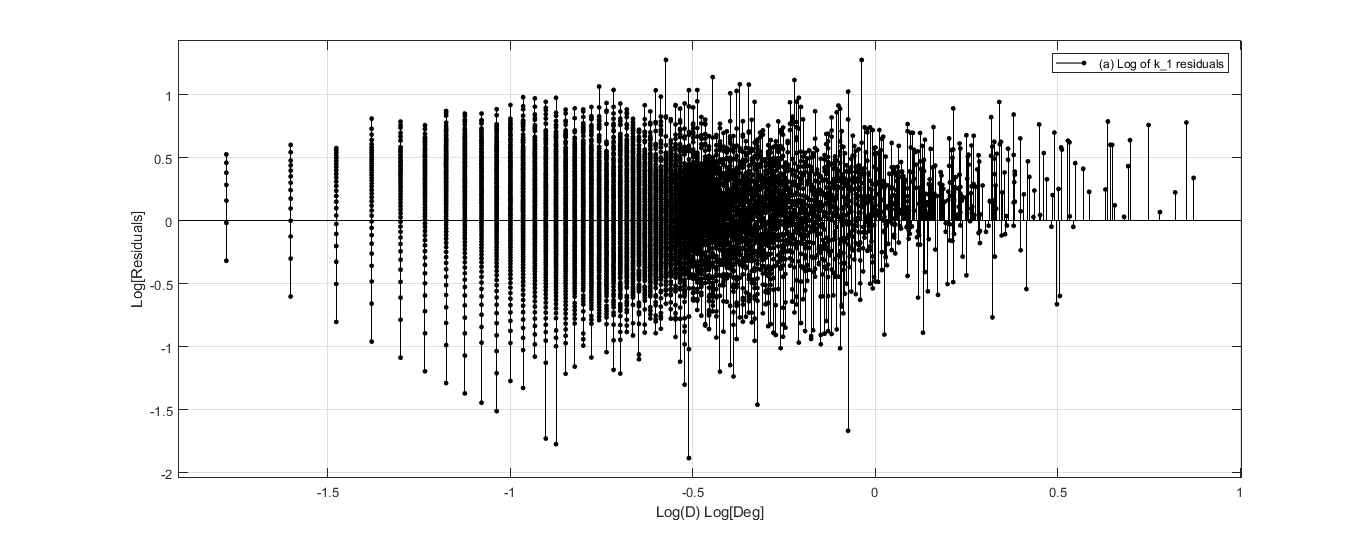}
	\includegraphics[width=14cm]{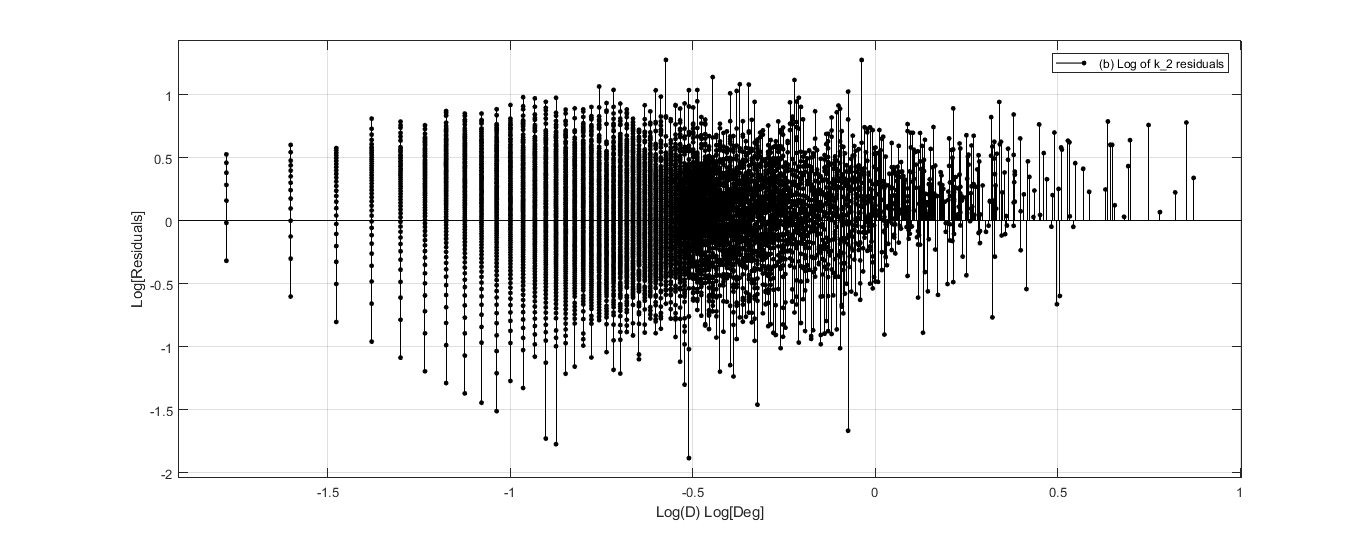}
	\includegraphics[width=14cm]{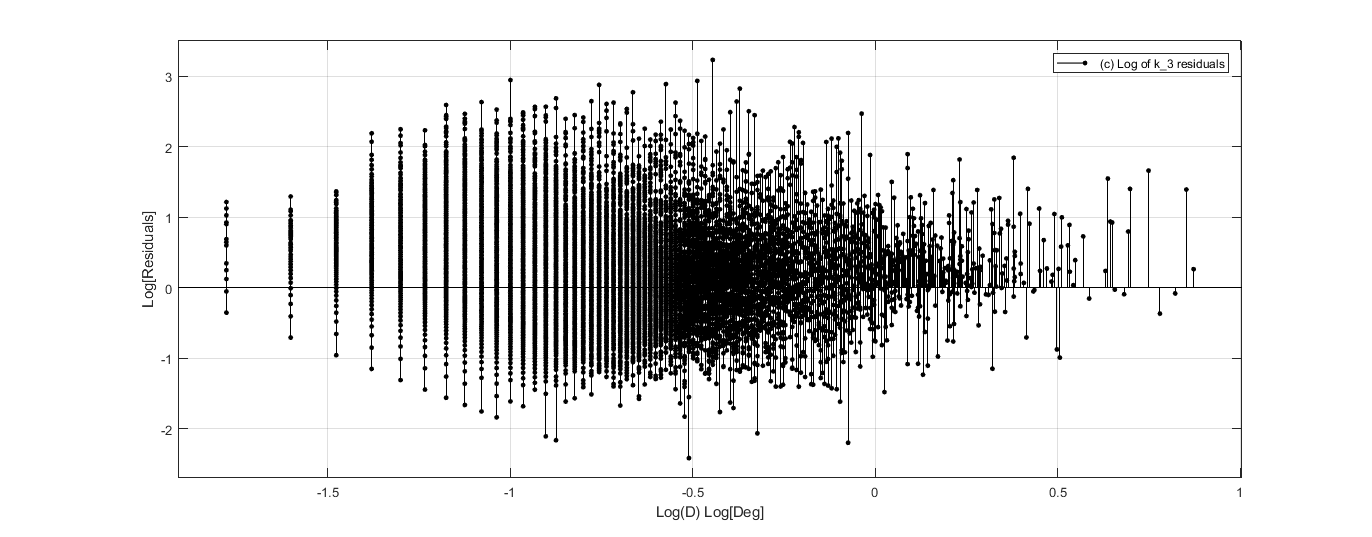}

	\caption{Residuals plot for $k_1$, $k_2$ and $k_3$. For $p=1$ we obtain that the maximum deviation in $k_1$ is of several tens of km/s in the size interval $D\in[10^{-0.7},10^{-0.2}]^\circ\simeq D\in[0.1995x,0.6410]^\circ$ which correspond to the rightmost red zones and to up to the left side of the blue zones in Figure \ref{fig:fig2} where there is agglutination of points (structural conglomeration), i.e. at the interval of $D$ where they are the most similar. We find that the residuals are dominantly negative for $p=1$. For $k_p=2$ the maximum value of the absolute value of the residuals is around 100 km$^2$ s$^{-2}$. In this case the residuals are symmetrical which indicates that the best fitted curve adjust better to the data. For $p=3$ the residuals are also almost symmetrical but they tend to vanish in the interval $D\in[10^{-0.2},10^{0.4}]^\circ\simeq D\in[0.6410,2.5119]^\circ$ which implies that the fitting is better in that interval of size $D$ . This interval corresponds approximately to intermediate to large sized molecular clouds (blue circles) in  Figure \ref{fig:fig2}(c) where there is also similarity between the points (agglutination of points) in the low end of the indicated interval. }\label{fig:fig3}
\end{figure*}

In Figure \ref{fig:fig2}, we display the statistical correlations between the $D$-space metrics and $k_p$ for raw $^{12}\text{CO}$ data across orders $p = 1, 2,$ and $3$. These are evaluated at the channels where individual molecular clouds achieve maximum spatial extension according to the metric $D$. For comparison, we also examine molecular clouds observed in channel 4 of the Purple Mountain Observatory (PMO) 13.7 m millimetre-wavelength telescope; in this secondary case, cloud areas are not strictly maximal, yielding negligible correlation in terms of Kolmogorov cascading but not shocks (see the analysis below). Single-channel morphologies for the MWISP sample clouds are detailed by \citet{Su2019} (see their Figures 6 and 7). 

We find that the correlations in the maximal-area channels exhibit an elongated trend with root-mean-square errors (RMSE) of $0.2044$, $0.2962$, and $0.4216$ for $p = 1, 2,$ and $3$, respectively. This aligns closely with the dispersion reported by \citet{Heyer2004,Heyer2009}, who found a $\sim 20\%$ scatter in their sample. Crucially, unlike those studies, our analysis does not attempt to associate these structure functions directly with the velocity dispersion $\sigma$ (see below and  Section \ref{sec:sec5}). The crimson error bars are exceptionally compact, confirming the statistical significance and robustness of the underlying trend. The mean amplitude error (representing the uncertainty in $A_D$) ranges between $0.0025$ and $0.0072$, while the uncertainty in the slopes ranges from $0.0023$ to $0.0047$. We used Robust Bisquare regression to obtain the linear trends. More details of the fitting procedure like 95\% confidence intervals can be found in Table \ref{tab:tab1}. The corresponding fitting residuals are presented in Figure \ref{fig:fig3}.

	Indeed, contrary to elsewhere, our correlations are naturally associated to the structure functions because of the validity of the condition
	
	\begin{equation}
		S_p(\delta r\ge D)=k_p\label{eq:eqSpD}
	\end{equation}
	
\noindent which comes solely from the theory of turbulence and Fourier analysis. So, our work is the only one in the literature that really has found a correlation that involves the p-th order structure functions, since it correlates the maximum linear distance (representative length) $D$ of the molecular cloud and the value to which the structure function converges at $D$ which for regular data its maximum value, $k_p(u)$. The representative length comes from a geometrical and analytical analysis of arbitrary turbulence morphologies, for a spherical cloud $D$ corresponds to the diameter of the cloud, for a PPV data cube to the diagonal of the rectangular box and for three-dimensional simulations to the major diagonal of the simulation cube. For other complex morphologies, e.g filaments, $D$ represents the maximum linear distance between non-vanishing velocities in the complex morphology, this is of immense utility because if the filaments are curved or arc-like, one can determine a representative distance of his largest linear length using Equation (\ref{eq:eqD2D}) or  (\ref{eq:eqD3D}). Furthermore, the value $k_p(u)$ is much more adequate than the dispersion $\sigma$, since $k_p(u)$ represents the p-th order-total-power as indicated by generalisations of the Parseval theorem, see \citet{Champeney1973}. Physically, in the three-dimensional case, $k_p(u)$ for $p=1$ is twice the total momentum per unit mass of the flow, for $p=2$ it is twice the total kinetic energy per unit mass and for $p=3$ is twice the third-order-total-power which is related to the maximum value of the third order Kolmogorov structure function and physically, to the rate of kinetic energy flow or dynamic power to overcome fluid drag, i.e $u^3$ is related to the drag in a fluid in motion. In the two-dimensional case $k_p(u)$ represents the pth-order-total power of the cloud but it does not leave to be related to the aforementioned physical variables.

We identify three distinct clustering zones in our $D-k_p(u)$ correlations: for $p=1$ (twice the total momentum per unit mass), $p=2$ (twice the total kinetic energy per unit mass) and $p=3$ (twice the total third-order-total power). The clustering zones are colour coded in red, green and blue in Figure \ref{fig:fig2}. The black line corresponds to the best fitted power-law to the ensemble of molecular clouds in $D-k_p(u)$ space and its parameters are given in Table \ref{tab:tab1}. Furthermore, we identified a  mathematical-physical property in our correlations that corresponds to physical reality: in the left-most part of the first three Panels (a), (b) and (c) in Figure \ref{fig:fig2}, we identified several vertical lines (red circles) that represent distinct values of $k_p(u)$ for the same or almost the same characteristic distance $D$. This indicates an evident observational fact, e.g. that spherical molecular clouds with the same diameter can have distinct total kinetic energy, momentum and rates or kinetic energy flow and drag, particularly the smallest clouds. Differently, the \citet{Larson1981} law predicts the same $\sigma$ for all clouds of the same radius $R$. This is due to the fact that his sample of clouds was small, and this is one of our main criticisms to \cite{Larson1981} $R-\sigma$ law.

For molecular clouds with $D=0.01^\circ$--$(1/3)^\circ$ (red circles) one can see an almost linear-up distribution in $D-k_p(u)$ space which indicates what has been discussed above, clouds with different characteristic/representative lengths can have different kinetic energy, momentum, energy flow and drag per unit mass. This is a property absent in the  \cite{Larson1981} law. However for $D\approx 0.3^\circ$--(1/3)$^\circ$, one can notice a swarming conglomeration/agglutination in the distribution of the molecular clouds in the first three panels of Figure \ref{fig:fig2}. This agglutination indicates, necessarily, similarity, that points out to another physical reality: \emph{some} clouds with the same characteristic length $D$ have similar p-th order-total-powers (kinetic energy per unit mass, momentum per unit mass, energy flow per unit mass and drag). This is also a relevant finding.

In the first three panels of Figure \ref{fig:fig2} one can also observe that for molecular clouds with $D\approx (1/3)^\circ$--$(1/2)^\circ$ degrees  their is a compact conglomeration of molecular clouds with different properties (green circles). These clouds are agglutinated in $D-k_p(u)$ space, that, as discussed before implies a certain degree of similarity in kinetic energy per unit mass, momentum per unit mass and energy flow and drag per unit mass. This green zone is also more compact that the red zone of smaller molecular clouds behind it (red circles). This means that their dispersion with respect to the fitted power-law is less  and that they tend to not adopt relatively small or large deviations in the values of energy, momentum and energy flow and drag compared with the smaller molecular clouds.

Finally, the high end of the $D-k_p(u)$ space, presents and elongated shape for molecular clouds with $D\approx (1/2)^\circ$--9$^\circ$. For $p=2$ and $p=1$ (energy and momentum) is somewhat agglutinated but less that the agglutinated portion of the red circles and green circles, this indicates less similarity between the larger molecular clouds. For p$=3$, after and initial agglutination, there is noticeable dispersion amongst the larger molecular clouds (in degrees). This means that their energy flow and drag are not that similar but are  dispersed moderately in $D-k_p(u)$ space for $D\approx 1^\circ$--$9^\circ$. This means that  drive a full scale turbulent energy cascade is either more distinct/varied in larger molecular clouds due to compromised energy flow and drag related to the third-order structure function, or, that the energy flows and drag drive energy cascades with different transfer intensity properties in the larger molecular clouds.

\subsection{Gradient filtering or not gradient filtering, that is the question}

As a reservation regarding the correlations found in Figure \ref{fig:fig2}, molecular clouds are dynamic systems whose rotation, shear, and large-scale coherent flows can significantly mask the underlying turbulent velocity field \citet{Stewart2022}. However, we establish beforehand that the majority of the MWISP sample is unaffected by rotation or other gradient-imposing velocity fields. To demonstrate this, we isolate the intrinsic turbulent motions following the methodology of \citet{Ma2025}, fitting a planar gradient model to the observed velocity fields of the form:

\begin{equation}
	m_{\text{grad}} = a''i + b''j + c
	\label{eq:eqpgrad}
\end{equation}

\noindent where $a''$, $b''$, and $c''$ are the fit parameters, and $i$ and $j$ represent the horizontal and vertical pixel coordinates, respectively. Subtracting this gradient mask from the velocity fields ensures that systematic bulk motions are successfully removed.

\begin{figure*}
	\includegraphics[width=8.85cm]{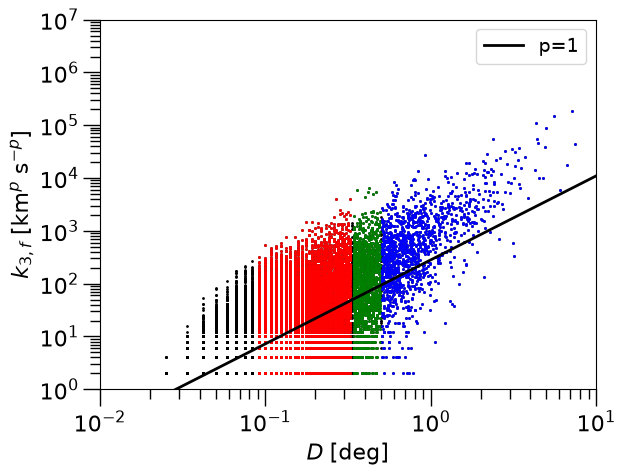}
	\includegraphics[width=8.85cm]{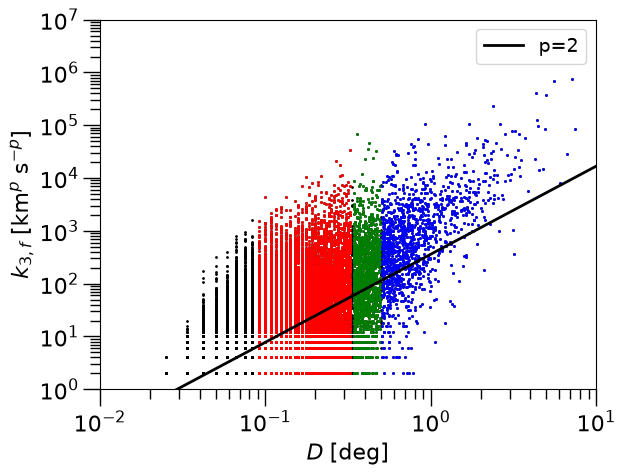}
	\includegraphics[width=8.85cm]{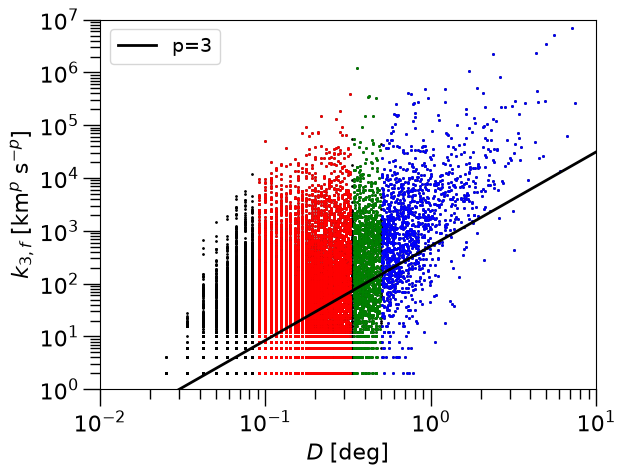}
	\caption{Diagram of the representative distance $D$ versus the gradient-filtered parameter $k_{p,\text{f}}(u)$. The first panel corresponds to $p=1$ (twice the total momentum per unit mass); the second to $p=2$ (twice the total kinetic energy per unit mass); the third to the third-order total power. All panels consider the maximum cloud area for individual clouds. The best-fitting line is shown in black. The root-mean-square errors are $0.5018$, $0.5709$, and $0.6228$ for $p = 1, 2, 3$, respectively, with coefficients of determination $R^2 = 0.4747, 0.4388,$ and $0.4961$. This indicates high scatter and a lack of correlation, except for the largest molecular clouds represented by the blue circles (with weak participation from part of the green circles).}
	\label{fig:fig4}
\end{figure*}

Crucially, our analysis reveals that there is no correlation—or at best, a very weak one—between angular size $D$ and the gradient-filtered total power $k_{p,f}$ (particularly for $p=3$; see Figure \ref{fig:fig4}). Statistically significant correlations exist primarily between $D$ and the raw $k_p$. After plane-gradient filtering, the red and green circles collapse into an almost uniform distribution, whereas the blue circles—corresponding to the largest, most energetic, and highest-momentum clouds—retain a distinct correlation with considerable dispersion. For $p=3$, this dispersion is compact and aligned with the energy flow direction and drag. Physically, this behaviour indicates that initiating and sustaining the turbulent energy cascade is intrinsically more complex and resistant to uniform evolution in these high-size (in degrees) cloud regimes.

Understanding the physical implications of these filtered correlations—and how they persist following planar mask removal [Equation (\ref{eq:eqpgrad})]—is paramount. Physically, the removal of large-scale planar fits may degrade the structural signal on the left-hand side of Equation (\ref{eq:eqSpD1}) in regimes where bulk gradients are intrinsically weak (e.g., slow rotation or low shear), or where large-scale velocity gradients are partially generated by wide shock ramps characteristic of supersonic, compressible turbulence ("burgulence").

In general, smaller molecular clouds exhibit lower linear rotational speeds than their larger counterparts, following the fundamental kinematic relation:
\begin{equation}
	\mathbf{v}_{\text{rot}} = \boldsymbol{\omega} \times \mathbf{r}
	\label{eq:eqvrot}
\end{equation}
Consequently, smaller structures possess inherently weaker rotational velocity gradients, allowing local turbulent fluctuations to dominate the velocity field. This is vividly illustrated in Figure \ref{fig:fig4}, where their characteristic momentum, energy, and inter-scale energy flux metrics ($p = 1, 2,$ and $3$) drop by nearly an order of magnitude following gradient filtering. 

This sharp reduction by a factor of roughly ten admits two distinct physical interpretations:
\begin{enumerate}
	\item[(a)] Rotation genuinely dominated the unfiltered kinematics, implying that the filtering procedure successfully strips away bulk motions to restore the clouds to a quiescent baseline.
	\item[(b)] Alternatively, \textit{a priori} expectations combined with the resulting uniform distribution—which lacks distinct clustering—suggest that these smaller systems were effectively depleted of active power variables (such as turbulent outflows and internal eddies) once rotational support was accounted for. Given that $v_{\text{rot}} \propto r^{1/2}$ \citep{Goodman1993}, hypothesis (b) appears particularly compelling for low-size (in degrees) regimes.
\end{enumerate}

For larger clouds (highlighted by blue circles), filtering similarly reduces total power variables by an order of magnitude; however, these massive structures preserve clear statistical scaling trends. Because their physical scale naturally sustains larger rotational velocities, the residual field retains substantial energy even after filtering, conserving the positive correlation between $k_p$ and $D$. Nevertheless, the disproportionate suppression of the $p = 3$ metric—which governs energy flow and dynamical drag—implies that the inter-scale energy cascade, whether driven or modulated by rotational shear, is severely disrupted when these bulk gradients are removed.

In order to rigorously address whether MWISP sample clouds should be filtered using a planar methodology, we employ a physically significant mathematical metric: the all-directions average directional derivative (or "circular gradient") evaluated over the area $\Omega$ of each molecular cloud. This utilises our refined implementation of the \citet{vonHoerner1951} method incorporated within our SFIRS turbulence analysis code. This refined version uses full circumferences and incomplete circular arcs (to properly account for boundary effects) rather than discrete velocity pairs.\footnote{We do not use the SFIRS main algorithm, which generalises the Cambridge school of turbulence algorithm for all real $p$ because, as the latter algorithm, it calculates correlation. Instead, our refined \citet{vonHoerner1951} method is ideal for the task of computing the average directional derivative (circular gradient); thus, although flawed for calculating structure functions, the \citet{vonHoerner1951} method—especially our refined version—is useful for other tasks as it calculates only over the domain of definition $\Omega$ of the flow.} Setting the separation distance in this method to $\delta r = 1 $ pixel [$(1/120)^\circ$] yields an exact average directional derivative for every pixel in the map. Summing these circular gradients across all pixels provides a robust measure of the total internal gradients.

As demonstrated in \citet{Anorve-Zeferino2026} (submitted to JFM), this procedure is mathematically equivalent to an active rotation around a pixel shifted from the centre of mass (or any arbitrary pixel with the same shift)—proving that passive local circular averaging mimics active domain rotation. In our modified \citet{vonHoerner1951} algorithm, the ensemble-averaged rotation rate serves as a direct diagnostic of rotational impact on the data. To quantify whether this gradient metric signifies genuine rotation, we compare it against the $p$-th order total power via a gradient density parameter. For $p=1$, this parameter is defined as:

\begin{equation}
	G_{\text{dens}} = \frac{[S_{1}^{\text{w}}(\boldsymbol{\delta r} = 1 \,{\rm pixel})]_{\text{von H\"oerner,SFIRS}}}{k_1}
	\label{eq:Gdens}
\end{equation}

\begin{figure*}
	\centering
	\includegraphics[width=5cm]{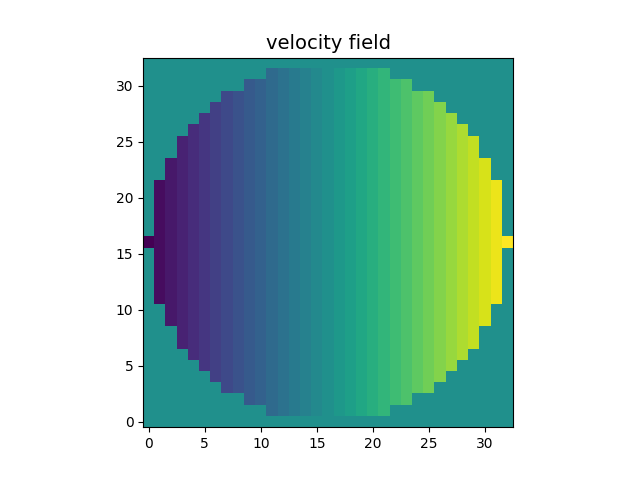}
	\includegraphics[width=5cm]{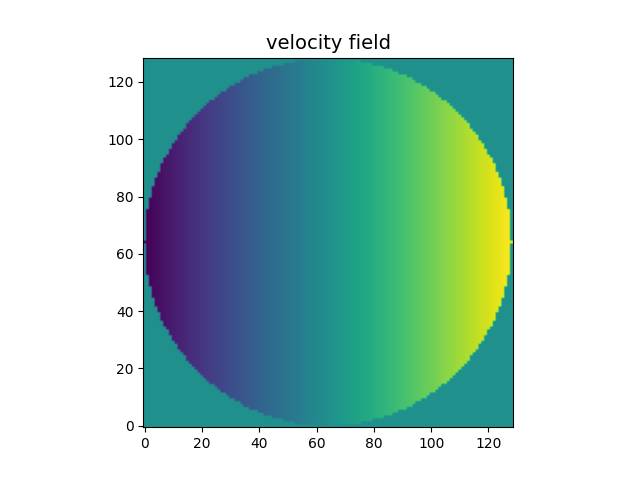}
	\includegraphics[width=5cm]{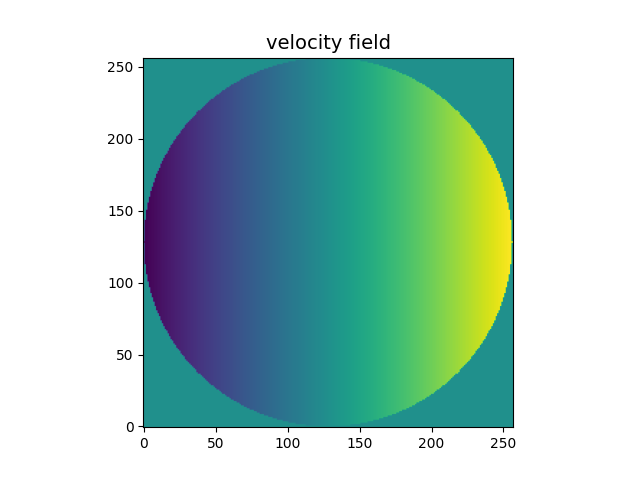}\\
	\includegraphics[width=5cm]{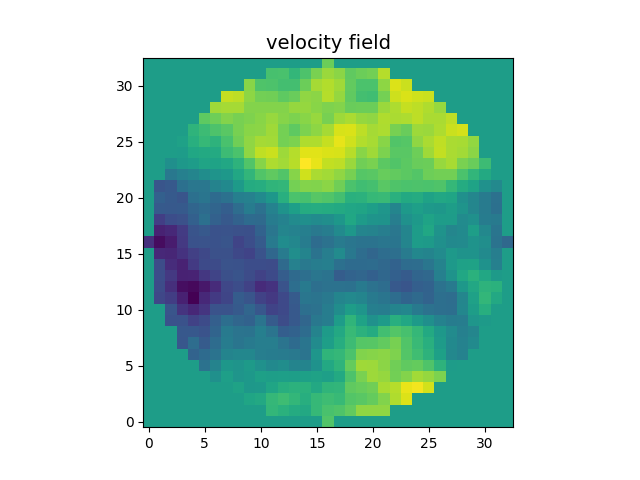}
	\includegraphics[width=5cm]{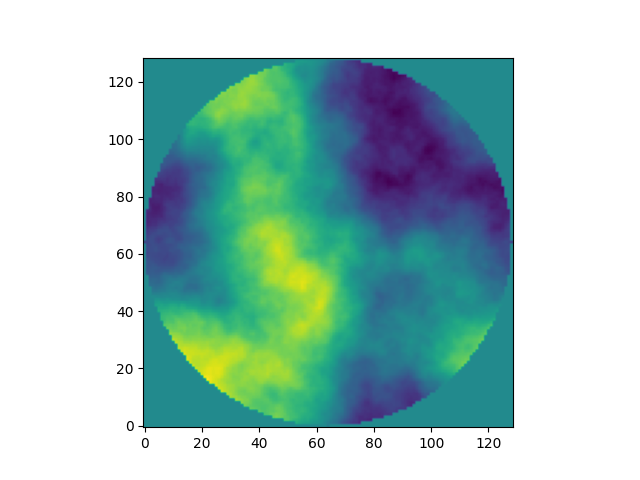}
	\includegraphics[width=5cm]{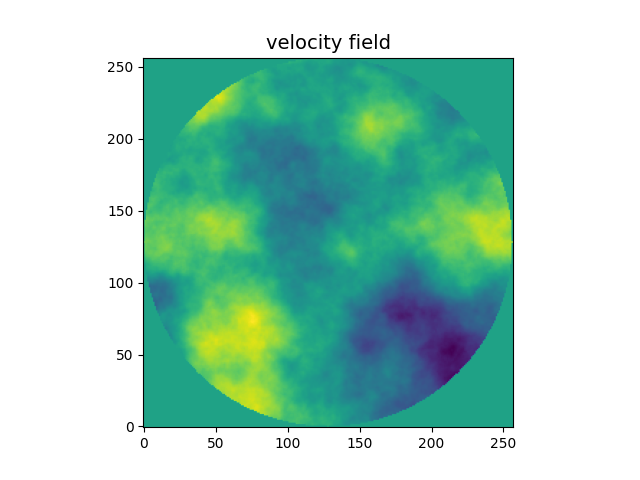}\\
	\includegraphics[width=5cm]{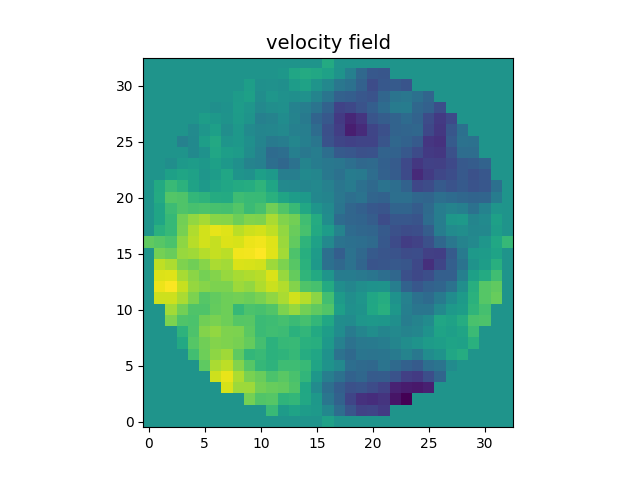}
	\includegraphics[width=5cm]{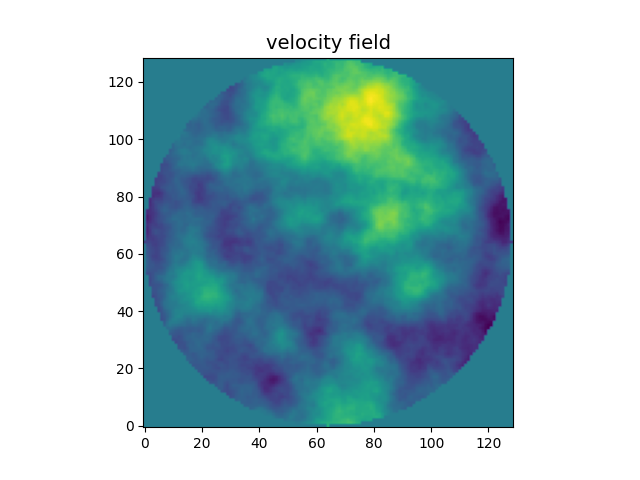}
	\includegraphics[width=5cm]{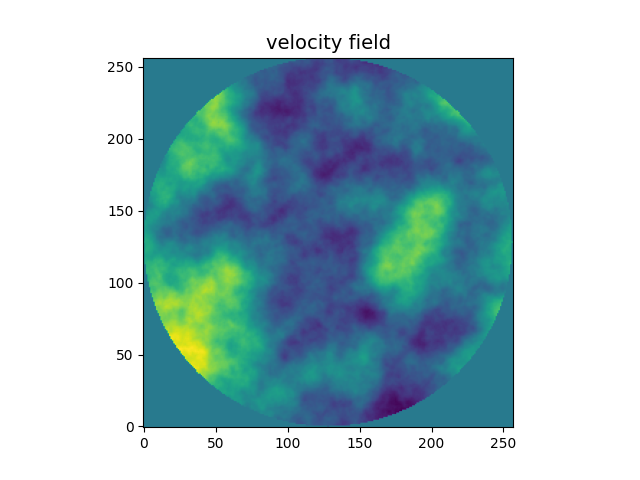}\\
	\includegraphics[width=5cm]{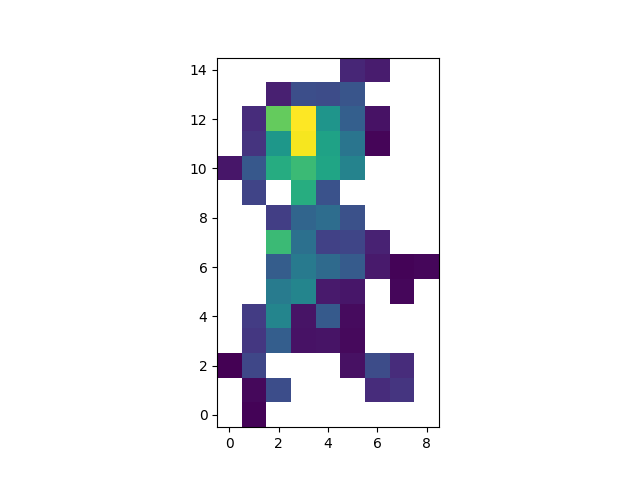}
	\includegraphics[width=7cm]{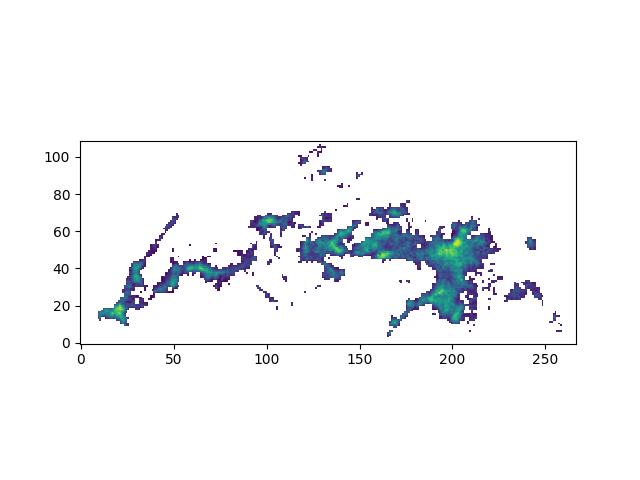}
	\includegraphics[width=7cm]{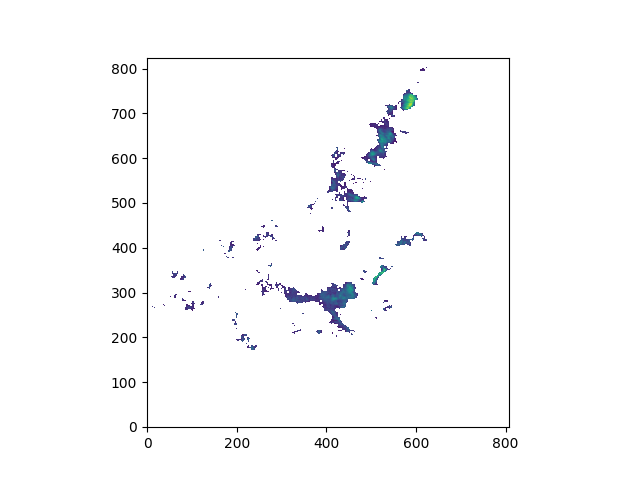}\\
	\caption{Test cases to detect planar rotation-induced gradients. \textbf{First row}: clouds where the velocity field is gradient-dominated, with diameters $D = 32, 128, 256$ pixels. \textbf{Second row}: clouds with velocity fields similar to the start-up fields in the simulations of \citet{Stewart2022} (same diameters). \textbf{Third row}: simulated molecular clouds with a pure turbulence power-law Fourier spectrum and no global rotation gradient (power index $-3.8$, velocity dispersion $1.5\text{ km s}^{-1}$, same diameters). \textbf{Fourth row}: clouds from the MWISP sample with $D = 16, 256, 893$ in pixel units, where the last $D$ is the largest in the entire MWISP sample of $103\,517$ molecular clouds.}
	\label{fig:fig5}
\end{figure*}

\begin{table*}
	\centering
	\caption{Gradient density parameter $G_{\text{dens}}$ evaluated for the test cases shown in Figure \ref{fig:fig5}. The cloud number indicates the position of the cloud in its respective row. $D_{\rm pixel}$ is the characteristic length in pixel units. The last three cloud numbers in the Table indicate the file number of the respective cloud in the MWISP sample: 103394, 54293 and 78573. This last cloud is the largest in the MWISP sample.}
	\begin{tabular}{lccc}
		\hline
		Cloud number & Row & $D_{\rm pixel}$ [pixels] & $G_{\text{dens}}$ \\
		\hline
		1 & 1 &  32  & 1.49460809 \\
		2 & 1 & 128  & 0.373988   \\
		3 & 1 & 256  & 0.18642981 \\
		1 & 2 &  32  & 2.21586905 \\
		2 & 2 & 128  & 0.86331273 \\
		3 & 2 & 256  & 0.51819828 \\
		1 & 3 &  32  & 2.3814122  \\
		2 & 3 & 128  & 0.93898241 \\
		3 & 3 & 256  & 0.61930788 \\
		103394 & 4 &  16  & 1.81727419 \\
		64293  & 4 & 256  & 1.55123737 \\
		78573  & 4 & 893  & 1.39496496 \\
		\hline
	\end{tabular}
	\label{tab:tab2}
\end{table*}

A high value of $G_{\text{dens}}$, as well as intermediate but acceptable values (see below), indicates that there are no planar gradients, whereas really small values of $G_{\text{dens}}$ indicate the presence of planar gradients resulting from a high degree of rotation. This will become more evident after analysing the following test cases. In order to test our gradient density metric, we analyse four cases: (a) planar-gradient-dominated clouds; (b) power-law turbulent clouds similar to the initial simulation states used in \citet{Stewart2022}; (c) simulated turbulent clouds with power-law Fourier spectra and velocity dispersion  (d) clouds from the MWISP sample, particularly large ones. The test cases are shown in Figure \ref{fig:fig5}, and their gradient densities $G_{\text{dens}}$ are listed in Table \ref{tab:tab2}.

From Table \ref{tab:tab2}, it is evident that rotation-gradient-dominated clouds have a small density gradient, less than $\approx 0.4 - 0.5$. This occurs because the values of adjacent pixels within a radius of $\delta r = 1$ are very similar, with the only drastic contrast existing in the centre of the cloud where the transition occurs [see figure 2 in \citet{Stewart2022}]. The sole exception is the gradient field with $D = 32$ pixels; this is a discretisation artefact caused by poor spatial resolution, where the values of pixels within $\delta r = 1$ differ sufficiently from the central pixel to produce an artificially large density gradient. Thus, this resolution effect must be taken into account for small clouds.

\begin{figure*}
	\centering
	\includegraphics[width=9cm]{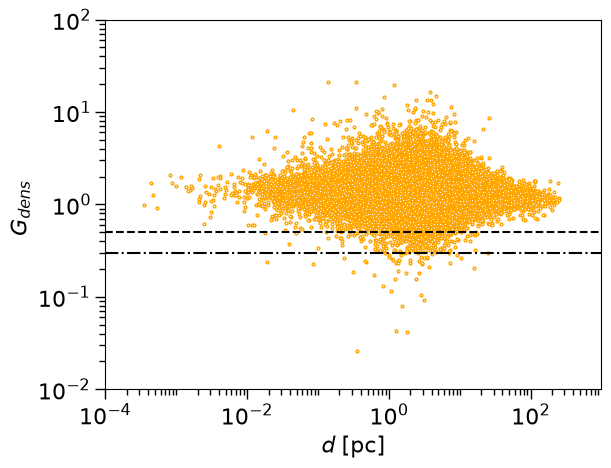}
	\includegraphics[width=9cm]{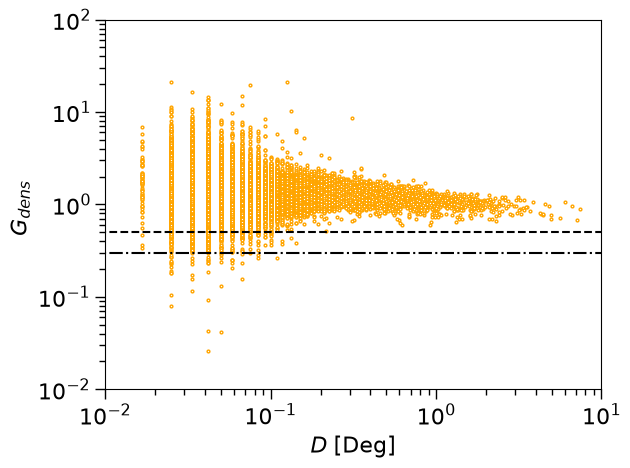}
	\caption{Gradient density $G_{\rm dens}$ versus physical characteristic distance $d$ and characteristic angular length $D$. The vast majority of molecular clouds in the MWISP sample have density gradients $G_{\text{dens}} > 0.5$, indicating that planar gradients do not dominate the sample. Only clouds with sizes $d = 1 - 9\text{ pc}$ exhibit density gradients between $0.3$ and $0.5$, corresponding to angular sizes $\lesssim 0.1^\circ$. The black dashed line indicates the limit $G_{\text{dens}} = 0.5$ and the dash-dotted black line the $G_{\text{dens}} =0.3$ limit.}
	\label{fig:fig6}
\end{figure*}

By contrast, for the \citet{Stewart2022}-type clouds and the simulated turbulent clouds with power-law Fourier spectra, the density gradient $G_{\text{dens}}$ exceeds $1$, well above the lower limit of $0.5$.  The same applies for the simulated turbulent clouds with a power-law Fourier spectra and velocity dispersion. Outstandingly, for all clouds in the MWISP sample, the density gradient values exceed $1$, indicating a low influence of bulk gradients and a dominance of a \emph{Motus dissectus cum varietate inordinata} velocity field (scattered motion with an inordinate variety of velocities)—or a ``tutti-frutti'' disordered turbulent velocity field, if one prefers. This behaviour is more akin to random fields in which the normalised structure function can take values larger than one, producing random signals as structure functions. To evaluate the gradient density across the entire sample, Figure \ref{fig:fig6} presents plots of $d - G_{\text{dens}}$ and $D - G_{\text{dens}}$.

\begin{figure*}
	\centering
	\includegraphics[width=7cm]{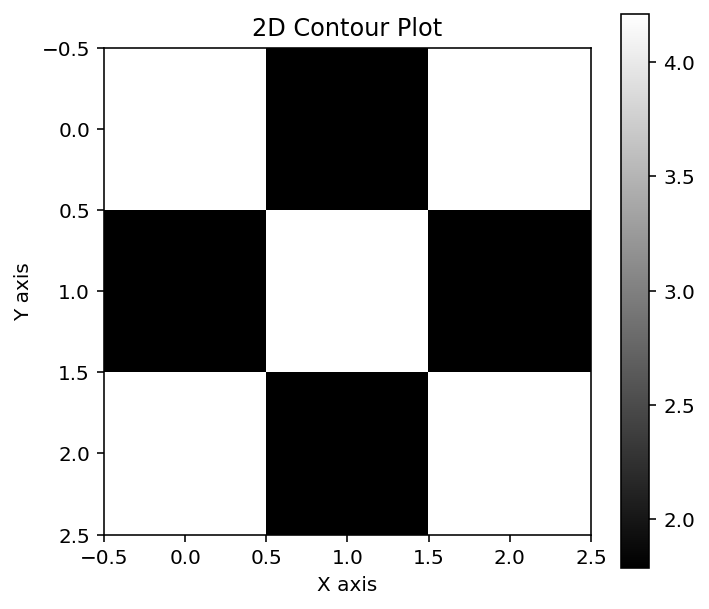}
	\includegraphics[width=7cm]{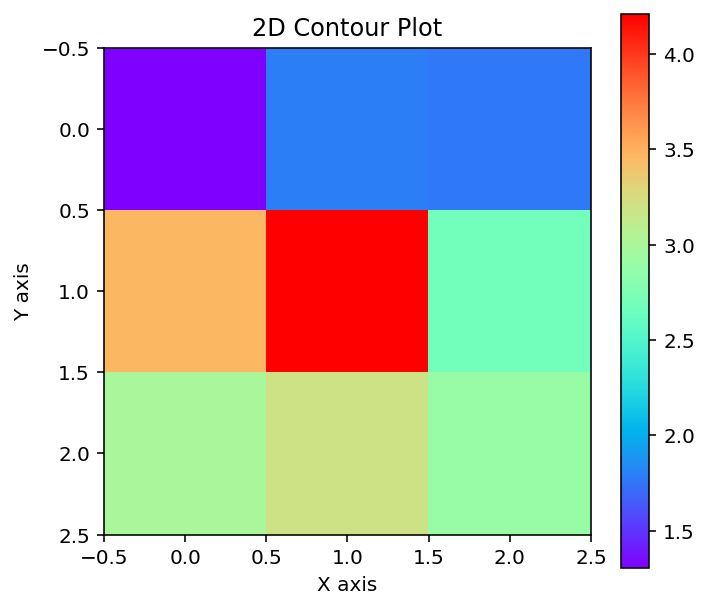}
	\caption{Chessboard unit square models illustrating local velocity contrasts and gradient densities equivalent to the disordered turbulent fields observed in the MWISP cloud 103394. Left Panel: chessboard model. Right panel: actual values around the maximum value in cloud 103394.}
	\label{fig:fig7}
\end{figure*}

Figure \ref{fig:fig6} indicates that, in general, the MWISP sample does not require cleaning from artificial planar gradients. To explain the ``tutti-frutti'' or \emph{Motus dissectus cum varietate inordinata} velocity field of the MWISP sample, we can reduce the explanation to a minimal example. Consider the chessboard unit squares presented in Figure \ref{fig:fig7}. A contrast of $0$ or $1$ would be too drastic for molecular clouds, so we choose reference values of cloud 103394 in the MWISP sample around its maximum value.  The chessboard unit square only has gradient "lines" in the diagonal directions, but not along the vertical and horizontal directions, since the diagonal have a larger length they make the local gradient dominant rather than smaller. The Left Panel in Figure \ref{fig:fig7} presents a chessboard model and the Right Panel uses the actual values for cloud 103394. For both panels, we obtain $G_{\text{dens}}\approx 0.5$ when divided by the mean on the central pixel and a smaller reference pixel, this is done to "emulate" the division by $k_1$. Since in structure functions what matters is the velocity difference $\delta v=4.2107-1.78483=2.42587$ km s$^{-1}$, this does not change for other values. In the Right Panel we present the actual values of the velocity around the maximum. For this configuration we also obtain $G_{\rm dens}\approx 0.5$ showing that the chessboard model applies for this cell. For other cells we obtain $G_{\rm dens}>1$ and since linear planar gradients do not possess such drastic velocity changes across a unit square as those shown in Figure \ref{fig:fig7} the conclusion that $0.5\le G_{\rm dens}\ge 1$ indicates a local roughness that does not imply planar gradients. The Right Panel illustrates the case were instead of two values we have several distinct values in the chessboard unit square, this would be equivalent to the ``tutti-frutti'' property observed in the MWISP sample; in general, for reasonable values of $\delta v$, we obtain density gradients between $0.5 \le G_{\text{dens}} \ge 1$. This implies that the scaling slopes represented in Figure \ref{fig:fig2} and reported in Table \ref{tab:tab1} are sound and correct.

Even when the abscissae of the plots in Figure \ref{fig:fig2} are in units of degrees, the obtained slopes are identical to those in parsecs, requiring only multiplication by the appropriate angular-to-physical conversion factor. However, a gritty issue remains: not all clouds are at the same distance. Thus, as we will show, a transformation of the point cloud in Figure \ref{fig:fig2} must be performed to obtain the corresponding plots with parsec units on the abscissae.

\subsection{The physical metric $d$- $k_p$ correlations; A justification for  Larson's-law (and its limitations)?}\label{sec:sec4.2}

	The scaling relation between the spatial extent $D$ and the velocity structure function yields the power law:
	\begin{equation}
		S_p^w(D) = A_{D} D^a \label{eq:eqSpD1}
	\end{equation}
	
	\noindent Taking the logarithm of both sides gives:
	\begin{equation}
		\log(S_p^w) = \log(A_D) + a \log(D) \label{eq:eqSpD2}
	\end{equation}
	
	\noindent Given the physical spatial transformation to find the size of the cloud in metric units $d \approx \mathcal{R} mD$, where $\mathcal{R}$ represents the heliocentric distance and  where $m$ is the factor of conversion from degrees to radians ($2\pi/180^\circ$), Equation~(\ref{eq:eqSpD1}) transforms into:
	\begin{equation}
		\log(S_p^w) = \log\left(\frac{A_D}{m^a\mathcal{R}^a}\right) + a \log(d) = \log\left(\frac{A_\theta}{m^a\mathcal{R}^a}\right) + a \log(\mathcal{R}m D) ]
		\label{eq:eqSpD3}
	\end{equation}
	
	Thus, the structure function, the distance to the cloud, the scaling exponent of the inertial range, and the physical size are fundamentally coupled mathematically. For objects located at identical distances $\mathcal{R}$, the relationship between the $p$-th order structure function and physical size $d$ exhibits a strict linear behaviour in log-log space. We could write
	
	\begin{equation}
		\log(S_p^{\rm w})=A(\mathcal{R};a,m) d^a \label{eq:edSpD4}
	\end{equation}

	However, because the MWISP cloud sample spans a wide range of distances, clouds sharing identical power-law slopes $a$ will exhibit varying vertical intercepts ($x = 0$ logarithmic offsets), thereby producing a family of parallel iso-distance linear traces across the $d$--$k_p$ parameter space. Points intersected by these iso-lines have the same distance $d$.

	\begin{figure*}
		\centering
		\includegraphics[width=8.5cm]{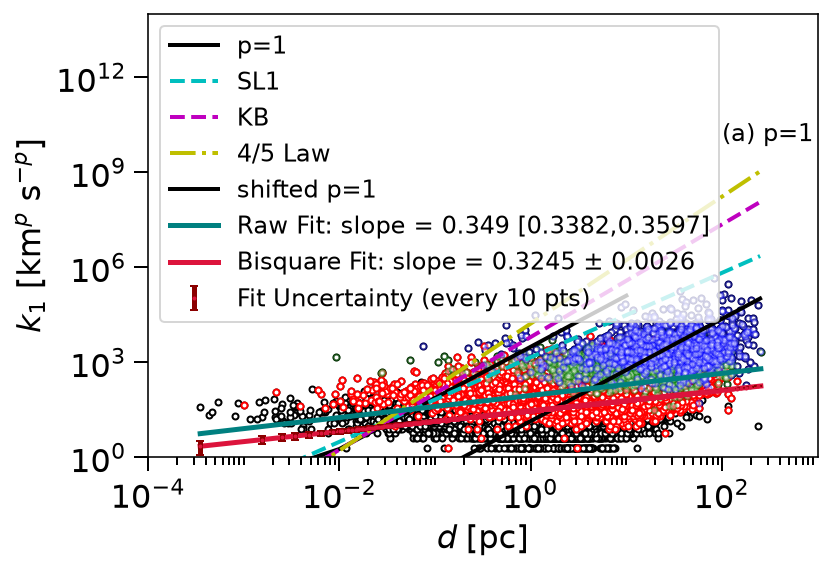}
		\includegraphics[width=8.5cm]{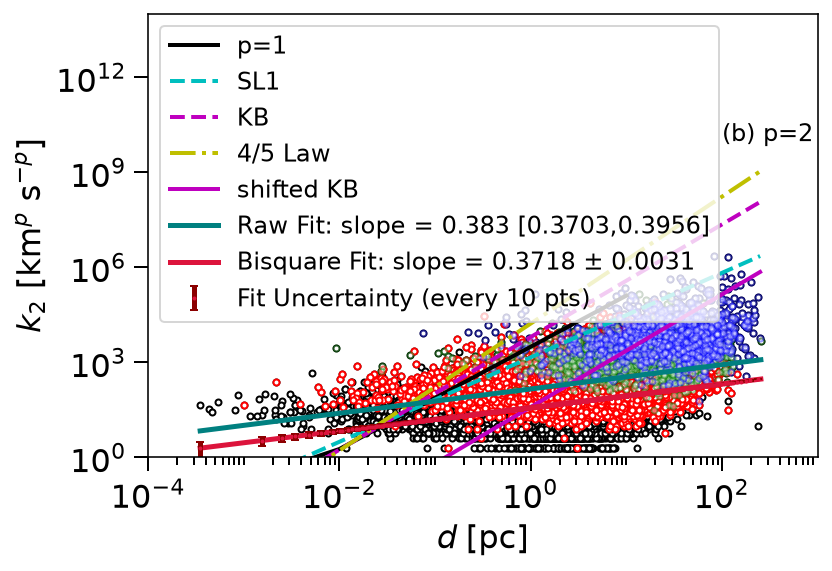}
		\includegraphics[width=8.5cm]{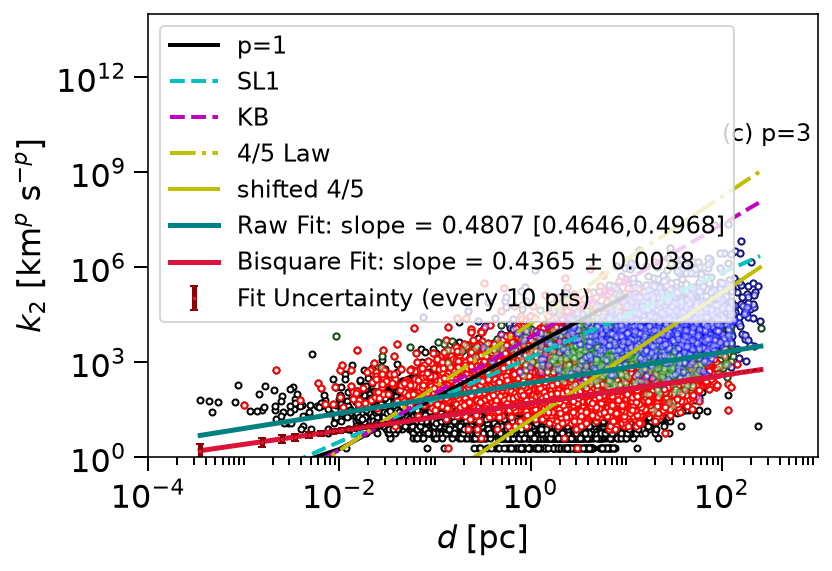}
		\caption{Plots of the characteristic size of the cloud $d$ vs. $k_p$ for $p=1,\,2,\, 3$. Notice the skewed shape of the resulting cloud of points similar to those found in \citet{Zhou2025} for other variables. The best fitting lines using bisquare least-squares is indicated by a crimson line. The best fitting line removing outliers and using ordinary least-squares correspond to the teal line. The best fitted exponents are indicated in the label of the Figure. The black points indicate clouds with $D\le (1/12)^\circ$ that were excluded from the regressions.  The shifted $p=1$, KB, and $4/5$ lines correspond to clouds located at the same distance $\mathcal{R}$ and with slope $a$, see Figure \ref{fig:fig2} and Table \ref{tab:tab1}. The magnitude of the shifts was chosen such that the lines approximately bisect the corresponding clouds of points. However, this
		choice is arbitrary, as the correspondence with clouds at the same distance $\mathcal{R}$ is preserved regardless of the magnitude of the shifts.}
		\label{fig:fig8}
	\end{figure*}

	In order to transform angular sizes to metric sizes we use the model of Galactic rotation of \citet{Brand1993} with parameters taken from \citet{Zhou2025}: we use $R_0=8.15$ kpc and $\Theta=236$ km s$^{-1}$. We set the vertical distance from the midplane to 590 pc matching the $5\sigma$ thick molecular disc boundary used in Zhou et al. (2025) and allow a maximum cloud size of 260 pc. From there we calculate the distance $\mathcal{R}$ to the molecular clouds and from there their size in pc. With this data we can plot a physical size $d$-$k_p$ diagram which notice is indeed a complex transformation  of the scatter plots present in Figure \ref{fig:fig1}: the slope of the equations does not change, it is still $a$ but however there is a change in the ordinate that goes as $[ \log(1/\mathcal{R}^a)]$ and thus points in the original diagram are shuffled in the horizontal coordinate producing a very different distribution of points. We present the result of the transformation in Figure \ref{fig:fig8}.

We find that the distributions of points in $d$-$k_p$ space have the characteristic elongated skewed "seed" shape found by \citet{Zhou2025} for other variables. For $p=1$ we found an exponent $a'=0.3245$--0.3490 for the best fitting line, while for $p=2$ we found an exponent $a'=0.3718$--0.3839. These two exponents are very close to the exponent found by \citet{Larson1981} for his $R-\sigma$ correlation. For $p=3$ we find an exponent $a'=0.3718$--0.4807 which is closer to the exponent of 0.5 found by \citet{Solomon1987}, see also \citet{Heyer2004,Heyer2009}.

Nevertheless, notice that the exponents adjusted through a bi-square regression method (crimson curves) only cross the red circles section of the "seed" distribution.  The regression lines obtained through raw least-squares method with outliers filtering (teal lines), adjust a bit better encompassing for $p=1$ and $p=2$ small regions of the green zone. For $p=3$ the raw least-squares with outliers filtering fit better the "seed" distribution almost bisecting the green zone. This implies that the Larson's-like laws only would apply for clouds with diameter $D\le(1/3)^\circ$, and the Heyer-Brunt-like lines for clouds with diameter $D\le(1/2)^\circ$,  see Figure \ref{fig:fig2}.

Notice, however, that these results imply that an arbitrary power-law with arbitrary (positive) exponent does not indicates necessarily turbulence, multiple physical phenomena follow power-law behaviours not only turbulence. This simply because \citet{Kolmogorov1991} established than for incompressible turbulence the second-order structure function must adopt the exponent $a_{\rm K}=2/3$ and the exponent for compressible turbulence should be expected to be larger. Nonetheless,  the exponents mentioned in the previous paragraph \emph{do} indicate turbulence because they emerged from values of the structure functions that correspond to a  physical length scale (in projected degrees or parsecs or any other length scale, see below) and through a complex transformation given by the equations of the model of  \citet{Brand1993} and equations (\ref{eq:eqSpD1})--(\ref{eq:eqSpD3}) and \emph{fundamentally} from the values of $k_1$, $k_2$ and $k_3$ plotted against our characteristic length metric $D$. This is the physical-mathematical reason why a law which such a  low  exponent as 0.38 indicates turbulence: their outcome from the  larger physically meaningful exponents of the structure function calculated versus a spacial scale measuring unit, see Figure \ref{fig:fig2}. Thus, this and the explanation in the paragraph below provides a theoretical foundation for the \citet{Larson1981} $R-\sigma$ law. Otherwise, a directly calculated second-order structure function which exponents smaller than $a_{\rm K}=2/3$ should be looked with reserve, specially in the case of compressible turbulence.

Notice that the ordinates in Figure \ref{fig:fig2} are the total-power variables $k_1$, $k_2$ and $k_3$ not the velocity dispersion $\sigma$. However; $k_2$ \emph{may} be related to this latter variable: \emph{if the mean of the velocity field $\mu$ is subtracted from the whole space} \emph{and the structure function is normalised by the size of the grid in pixel $I\times J$ pixels$^2$ }; then $k_2$ transforms in $2\sigma^2$, which closes the relation of our metrics with the Larson law. However, subtracting the mean from all space to preserve the total-power and keep the Galilean invariance of the structure functions is unphysical, since the Cartesian empty space, with null velocity would adopt the value $-\mu$ to preserve the true structure function of the data.  This happens when the structure functions are calculated with the algorithm(s) of the Cambridge School of Turbulence and the Russian School of turbulence \cite{Batchelor1949,Batchelor1951,Monin1971} or with our algorithm SFIRS \citep[][submitted to JFM]{Anorve-Zeferino2026} which are according to our exhaustive analysis of the literature of Astrophysics and Fluid Mechanics the only algorithms capable of calculating correctly, up to machine numerical precision the structure functions. Hence, the convergence of the second-order structure function to $2\sigma^2$ implies just removing the mean from the data on the domain of definition of the flow $\Omega$ but this may pre-condition the data in a spurious manner and change the true structure function to one with slopes less or much less than $a_{\rm K}=2/3$, that many authors indiscriminately interpreted as indicators of turbulence, contradicting in the strict sense the theories of \cite{Kolmogorov1991} and Burgers, see \citet{Bouchaud1995,Frisch1995,Xie2021}. In \citet{Anorve-Zeferino2026} we demonstrated that the \citet{vonHoerner1951} algorithm is flawed as it does not reckons the correct structure functions. However, if the correlation function is (very) small/weak, the \cite{vonHoerner1951} algorithm converges very rapidly (from small values of $\delta r$ to the largest ones allowed by such algorithm) to $<\boldsymbol{u}^2(\boldsymbol{r})>+<\boldsymbol{u}^2(\boldsymbol{r}+\boldsymbol{\delta r})>$ which is equal to $k_2$ if the data is filtered only with the necessary pre-processing steps, i.e. without subtracting $\mu$ to obtain the convergence to $2\sigma^2$.\footnote{\citet{Kolmogorov1991} himself \emph{never} framed the subtraction of the mean from the velocity field to calculate structure functions, this was devised later by other authors when \emph{small} turbulent motions were entrained in a strong mean field. Otherwise removing the mean from the velocity field, particularly for astronomical data can damage the coherent velocity structure of the field, specially if violent extended regions corresponding to the tails of the velocity PDF are present (i.e. if the perturbations are not small or not that small), see Paper I and Paper II for a detailed analysis of this effect.} Because of this reason, papers in the literature that "confirm" that the \citet{vonHoerner1951} algorithm converge to $2\sigma^2$ abound in the literature, however, our review confirms that this is because  their data has very small correlation functions, for normal or large correlation functions, the \citet{vonHoerner1951} algorithm fails to calculate correctly the structure functions \citep[][submitted to JFM]{Anorve-Zeferino2026}. This is also a rebuttal to the criticism of \citet{Garcia-Vazquez2026}  of Paper II, since they misunderstood the complex analysis and subtleties  and exactness of our real-space algorithm SFIRS that calculates correlation \citep[see][and many others]{Kolmogorov1991,Batchelor1949,Batchelor1951,Monin1971,Benzi1993,Eckhardt1999,Schumacher1999,Antonia2000,Antonia2004}, not biased variance as the commonplace \citet{vonHoerner1951} algorithm does.

Another issue, is that according to the transformation discussed in the previous paragraph, the ordinate of the correlations must/may be 2$\sigma^2$ instead of $\sigma$, and, unless the correlation is invariant to taking the square root of $\sigma$ it has been very difficult to explain the exponent of 0.38 of the Larson $R-\sigma$ law through mathematical models. A common procedure in the literature is to try to justify  the exponent of 0.38 is to take square root of calculated second-order structure functions $S_2(\delta r)$ to obtain close exponents. However, this implies that the actual exponent of  such $S_2(\delta r)$  (which follows a power-law in the inertial range) is $2\times 0.38= 0.76$ a more reasonable value for compressible turbulence, and that is in agreement which what we found in Paper I and Paper II and also coincides with the exponent found by \citet{Boldyrev2002} for the second-order structure function for hybrid Kolmogorov-Burgers turbulence.

Finally, the reason why the trend lines in Figure \ref{fig:fig8} do not reach to the top of the skewed points distribution shown in \ref{fig:fig8} is the large number of clouds with an angular size $\le (1/3)^\circ$ (red circles in Figures \ref{fig:fig2} and \ref{fig:fig8}): when excluding the molecular clouds with $D\le (1/12)^\circ$ the number of such small clouds is 27237 ($(1/12)^\circ<D\le (1/3)^\circ$), whereas the number of green marked clouds ($D=(1/3)^\circ$--(1/2)$^\circ$) is 1646 and the blue marked clouds ($D\ge (1/2)^\circ$) are only 1389. This excess of small molecular clouds has been pointed out by \cite{Zhou2025,Zhou2026}. This excess makes the slope of the fitted line small because they dominate in statistical weight. Even filtering most of the outliers or even considering clouds with $D>35$ pixels, i.e. larger than $(7/24)^\circ$ only, the trends persist on indices similar to 0.3x and 0.4x. However, a nice property of the trends presented in Figure \ref{fig:fig2} (see also Table \ref{tab:tab1}) is that if the trend lines found in Figure \ref{fig:fig2} are shifted they bisect almost perfectly the distributions of data presented in Figure \ref{fig:fig8} according to the value of $p$ to which they correspond. The reason for this is the transformation indicated in Equation (\ref{eq:eqSpD3}) which at the same time implies that the clouds over all the family of shifted lines with exponent $a$ are  located at the same distance  $\mathcal{R}$. This does not apply though to the best fitted Larson-like lines in Figure \ref{fig:fig8} because their regression depended intrinsically in multiple distances $\mathcal{R}$ and they have exponents $a'$, not $a$, compare Figure \ref{fig:fig2} with Figure \ref{fig:fig8}.

We close this Subsection remarking that the slopes obtained in Figure \ref{fig:fig2} come from a distance measurement parameter $D$ in degrees. However, if one would have the pixel conversion parameter from degrees to pc as for the MUSE maps analysed in Papers I and Paper II, one would just need to multiply by the factor to make the conversion without affecting the exponent $a$ of the associated power law. However; since in this case we have multiple distances $\mathcal{R}$ that transforms the RHS of Equations (\ref{eq:eqSpD1})-(\ref{eq:eqSpD3}) by shifting the points horizontally, such transformation also scrambles the LHS, shifting the corresponding value of the structure function $S_p^{\rm w}$ to a different position: the results is our analogy of the \citet{Larson1981} $R-\sigma$ law which is more complex in nature and implication than the original one, see Figure \ref{fig:fig8}.

\subsection{A statistical explanation of the 0.3x  and 0.4x indices}\label{sec:sec4.3}

Rewriting Equation (\ref{eq:eqSpD3}) slightly differently we get:

\begin{equation}
	log(S_p^{\rm w})=\log\left(\frac{A_D}{m^a}\right)-a\log(\mathcal{R})+a\log(d);
\end{equation}

\noindent since the first term in the RHS is a constant its variance is zero. The second and third terms differently have non-zero variances. Now, from the theory of Ordinary Least squares, the exponent of the linear regression is:

\begin{equation}
a'=	\frac{\text{Cov}[\log(S_p^{\rm w}),\log(d)]}{\text{Var}(\log(d)}=\frac{\text{Cov}[\log(S_p^{\rm w}),\log(D)]}{\text{Var}[\log(D)]+\text{Var}[\log(\mathcal{R})]};
\end{equation}

\noindent since $\log(\mathcal{R})$  is independent of $\log(S_p^{\rm w})$ and $\log(D)$. We can then simplify the Covariance in the numerator using Equation (\ref{eq:eqSpD1}) to get
	
\begin{equation}
a'=	a\frac{\text{Var}[\log(D)]}{\text{Var}[\log(D)]+\text{Var}[\log(\mathcal{R})]}. \label{eq:eqadilu}
\end{equation}

The previous operation is know as regression dilution or attenuation and it specifically indicates that the new exponent $a'$ comes from the distribution that contained the previous exponent $a$. Now, we will make a major assumption and suppose that the clouds are distributed uniformly with heliocentric distance and that the angular size for the red marked clouds to which the Larson-like law seems to fit also follows a uniform distribution. The variance of a uniform distribution in the interval $[\alpha,\beta]$ is:

\begin{equation}
	\Sigma= \frac{(\beta-\alpha)^2}{12}.
\end{equation} 

Assuming a mean distance for the red clouds of 3076.8 pc (from the data) and a minimal cloud distance of 200 pc, a maximal angular size of $(1/3)^\circ$ which is the maximum angular size of the red marked clouds and a minimal angular size of $(1/12)^\circ$, i.e. clouds with $D$ larger than 10 pixels, we have that the RHS of  Equation (\ref{eq:eqadilu}) is $\approx a(0.1840)$. Then we have $a'_2=1.7782(0.1840)=0.3272$ and $a'_3=2.003(0.1840)=0.3686$, close to the \cite{Larson1981} exponent. However, these results are sensitive to the chosen lower limits, if instead of 200 pc we choose a distance of 300 pc for the nearest clouds we get instead $a'_2=0.4148$ and $a'_3=0.4671$, numbers between the \citet{Larson1981} and \cite{Solomon1987} exponents.Furthermore, in summary, the assumption of a uniform distribution might
constitute a limitation in reproducing the exponents reported
by \citet{Larson1981} and \citet{Solomon1987,Heyer2004,Heyer2009}. However, the main point remarked here is that there is a statistical explanation also for our derived indices.

\section{Discussion} \label{sec:sec5}

We have found three different zones in our physically motivated correlations $D-k_p(u)$, see Figure \ref{fig:fig2}. This provides a new  framework to compare with observations and high resolution numerical simulations of turbulence in molecular clouds, see also the exponents of the fitted power laws in Table \ref{tab:tab1}. These exponents are interesting because they are larger than 1 (one) which  is the exponent for Burgers turbulence while 2/3 is the exponent for Kolmogorov turbulence, and 1/3 is close to the exponent in the inertial range for the first-order structure function predicted by some theories like the \cite{She1994} and \citet{Boldyrev2002} scaling theories. This suggests, that Kolmogorov and Burgers turbulence are both present in molecular clouds: the first acting by producing an inverse energy cascade and the other characterised by dominance of shock structures, see \cite{Batchelor1949,Batchelor1951,Kolmogorov1991,Monin1971,Bouchaud1995,Frisch1995,Xie2021}. Furthermore, in Appendices \ref{sec:secA} and \ref{sec:secB}, we  prove that Burgers and Kolmogorov turbulence are also both present in the Huygens region (see also Paper I and Paper II) affecting each other as multiplicative noise and this supports our findings for the MWISP sample. Thus, given the exponents of our found correlations, see Table \ref{tab:tab1}, Kolmogorov and Burgers turbulence are also both present  in the MWISP sample. We have  shown this using p-th order correlation functions and asymptotic expansions of the model of \citet{Garcia-Vazquez2023} for the second-order structure function, see Appendices \ref{sec:secA} and \ref{sec:secB}. If this is the case for several or many of the molecular clouds in the MWISP sample, the multiplicative noise inter-effect of both types of turbulence would simple add the exponents of the power laws of each one in the inertial range to obtain $a=1+\frac{2}{3}$. The same applies in the case in which the exponent is 1+$\frac{1}{3}$, however, we have found exponents larger than 1/3 for the first-order-structure function, see Paper I and Paper II.

\subsection{Interpretation of the found trends and confirmation of the theoretical Kolmogorov exponent $\alpha_3=1.0$ for p=3}

\begin{figure*}
	\includegraphics[width=14cm]{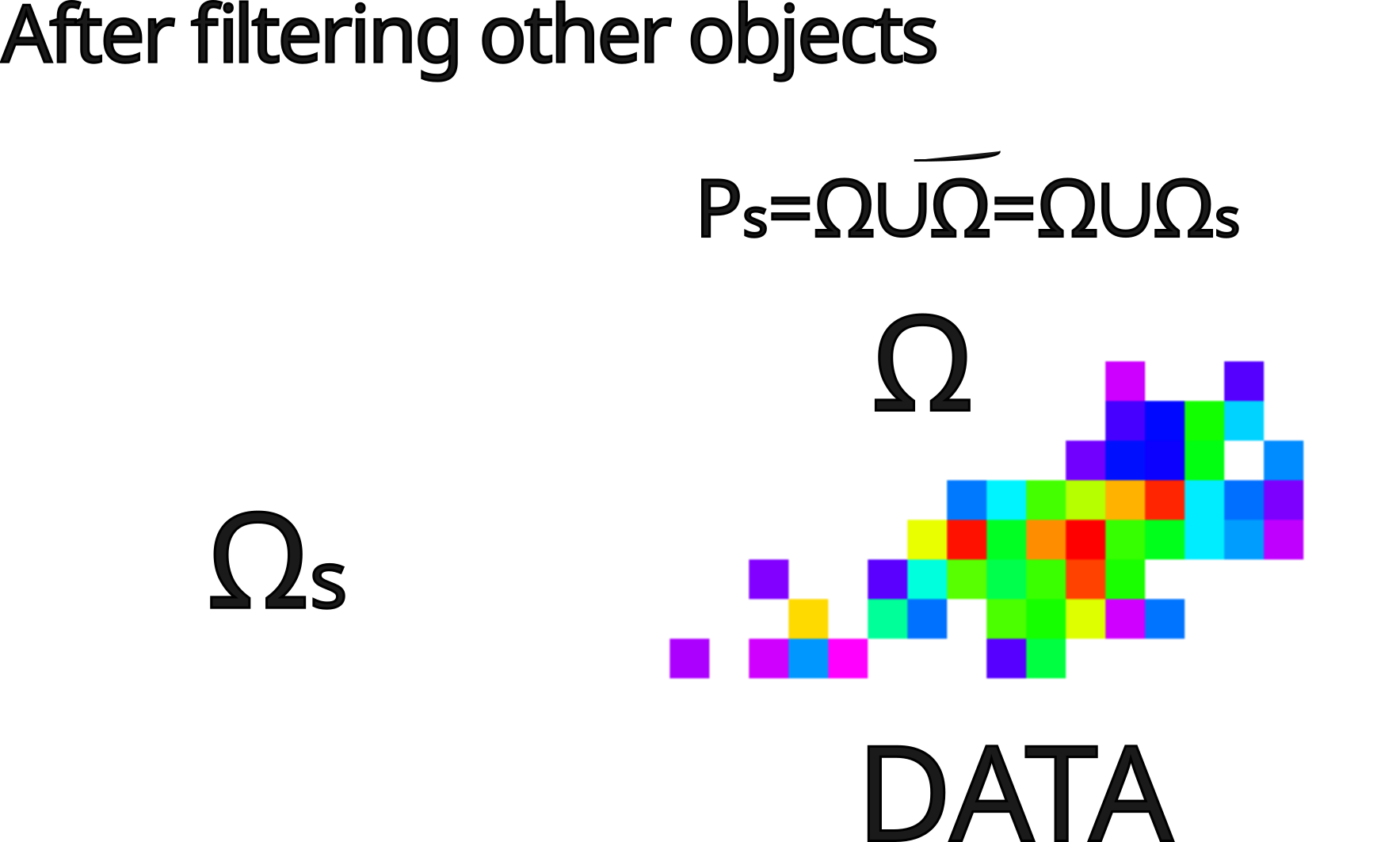}

	\caption{Figure showing how the data is defined according to  Russian School of Turbulence founded by \citet{Kolmogorov1991} and the Cambridge School of Turbulence founded by \citet{Batchelor1949,Batchelor1951}.  Physical space $P_s$ is defined mathematically as $P_s=\Omega\cup\bar{\Omega}$ where $\Omega$ is the domain of definition of the flow. Thus, $\bar{\Omega}$  is the complement and corresponds to the free space $\Omega_s$ where the flow velocity is $u(\bar{\Omega})=0$. This way, the flow velocity can be defined as a piecewise function defined over all space.}\label{fig:fig9}
\end{figure*}

The minimum size of a cloud in the sample is $D_{\rm min}= (1/120)^\circ$,  which implies that the cloud has a size of one pixel. Notice also that the fitted power-laws in Figure \ref{fig:fig2} with their parameters give in Table \ref{tab:tab1} have an exponent $\alpha_p>1=1+\alpha_{\rm noise}$. The exponent of 1 for $p=2$ indicates that Burgers turbulence is present in the molecular clouds of the MWISP sample. We interpret the excess from one as a single coefficient $\alpha_{\rm noise}$ as the contribution of Kolmogorov turbulence acting as multiplicative noise. This implies that both Burgers and Kolmogorov are present in molecular clouds acting simultaneously and interacting, affecting their features as multiplicative noise. The explanation for this is given below. For the moment notice that the exponent for the curve for $p=1$ is larger than the theoretical limit of $1+1/3$, which indicates that the regression model predicts a curve  with a larger slope than the \cite{She1994} model, which predict an exponent:

\begin{equation}
	\alpha_{\rm SL} = \frac{p}{9}+2[1-\left(\frac{2}{3}\right)^{p/3}];
\end{equation}

\noindent thus, according to the  \cite{She1994} scaling, $\alpha_{\rm noise}=0.363950181$ where we have assumed that the exponent of the structure functions correspond to multiplicative noise interacting with Burgers turbulence present in the region. The exponents for the whole MWISP sample of 103517 molecular clouds for $p=1$ and $p=2$ are in agreement with large degree of precision with the exponents found for the Huygens region $\alpha_{\rm 1,H\alpha}=0.6064$, $\alpha_{\rm 2,H\alpha}=0.6868$. This similarity from an independent large sample provides verification of the truthfulness of our exact algorithm and serves as rebuttal to the criticism in \citet{Garcia-Vazquez2026}: notice that they failed to notice than in the spectral theory of the Cambridge School of Turbulence and the Russian School of Turbulence \citep[see e.g.][]{Batchelor1949,Batchelor1951,Monin1971} the flow velocity is defined as a function $u(x,y,z)$ defined \emph{over all} space; thus $u(x,y,z)$ has definite values over its domain of definition $\Omega$ and has zero values in the rest of the space $\bar{\Omega}$; see Figure \ref{fig:fig9} where Physical Space $P_s$ is clearly defined. For the Huygens region, we have found that for the [N II] 6584 and [S II] 6731 lines $\alpha_{\rm 2}=0.72$--0.84. So there is good agreement between the exponent found here with the MWISP sample $\alpha_{\rm noise}=\alpha-1$ and the exponents reported in Papers I and II. However, in Paper II we find that for $p=2$ $\alpha_{\rm 2,H\alpha}=0.7281$ for the H$\alpha$ line and $\alpha_3\approx 0.84$ for the [N II] 6584 and [S II] 6731 lines. However for the MWISP sample we find $\alpha_{\rm noise, 3}=2.0003-1=1.004\approx 1$. This is a very remarkable finding that we will explain below. \footnote{Of course, the data in $\Omega$ has to be cleaned to avoid the inclusion of neighbouring objects, proper motion of the cloud with respect to Earth, rotation, invalid pixels, etc.}

According to the Cambridge School of Turbulence  and the Russian School of turbulence spectral algorithm \citet{Batchelor1949,Batchelor1951,Monin1971} the velocity function is

\begin{equation}
	u(x,y,z) = \left\{ 
	\begin{array}{ll}
	u(\Omega) \; \text{if flow on $\Omega$}   \\
	0 \; \text{if flow on $\bar{\Omega}$ } 
	\end{array}
	\right.\label{eq:equ3D}
\end{equation}

\noindent in the three-dimensional case. In the two-dimensional case the velocity of the flow is given by

\begin{equation}
	u(x,y) = \left\{ 
	\begin{array}{ll}
		u(\Omega) \; \text{if flow on $\Omega$}   \\
		0 \; \text{if flow on $\bar{\Omega}$ } 
	\end{array}
	\right.\label{eq:equ2D}
\end{equation}

\noindent then the second-order structure function is calculated with the spectral algorithm of the Cambridge School of Turbulence and the Russian School of turbulence:\footnote{This school started with Kolmogorov first on the Russian side and with Batchelor in the British side, who translated from the Russian the seminal papers of Kolmogorov introducing them to the English-speaking world}

\begin{equation}
	S_2(\delta r)= 2[C(0)-C(\delta r)]\label{eq:eqRB}
\end{equation}

\noindent  where $C(\delta r)$ is the circular correlation function which is calculated using the Fourier correlation theorem see \citet{Eckhardt1999,Schumacher1999}. Thus, zero-padding is necessary to calculate the correlations if the Cambridge School of Turbulence spectral algorithm is used. In Paper II we presented an exact algorithm in real space that recovers exactly the results of the Cambridge School of Turbulence spectral algorithm for $p=2$ but works for all real positive $p$. Notice that for very large $\delta r$ the correlation function falls to zero and thus $S_2(\delta r>D)\rightarrow C(0)$ as found and generalised in Paper II for all real  $p$. Thence, In Paper II and in \citet[][submitted to JFM]{Anorve-Zeferino2026}, we proved that for $\delta r\ge D$ all structure functions exhibit a flat plateau at the level of $k_p$ which for $p=2$ is given by $k_2=2C(0)$ as can be deduced from Eq. (\ref{eq:eqRB}). \citet{Garcia-Vazquez2026} failed to recognise this and instead use the traditional \citet{vonHoerner1951} velocity pairs algorithm. Such algorithm does not calculate correlations but incomplete biased variances that decay for large $\delta r$ --see their figure 8-- due to edge effects, as we have proved both numerical and analytically \citet[][submitted to JFM]{Anorve-Zeferino2026}. Contrarily,  examples of structure functions that correctly display a large flat plateau for large $\delta r$ abound in the Fluids Mechanics literature, see e.g. \cite{Monin1971,Benzi1993,Eckhardt1999,Schumacher1999,Antonia2000,Antonia2004,Biferale2025,Anorve-Zeferino2019,Clerc2019,Cucchetti2019,Anorve-Zeferino2023,Anorve-Zeferino2026} and review the literature of Fluid Mechanics where the spectral algorithm is used very often. Unfortunately, the spectral algorithm seems to be almost unknown in astrophysics where the velocity pairs biased and flawed\footnote{Detailed proof of this can be provided under request} algorithm of \citet{vonHoerner1951} algorithm is preferred. In Paper II, we generalise the spectral algorithm for all reals $p$ constructing a general real space method which considers adequately necessary and sufficient zero padding to introduce physical space and calculate adequately the correlation functions without any bias or aliasing and to optimise the calculation time. Up to our knowledge, the real space algorithm introduced in Paper II is the only one that works for all real $p$.\footnote{Note that if negative velocities are present, one has to constraint the value of $p$ accordingly}

Now and importantly, \citet{Kolmogorov1991b} derived the 4/5-law in 1941: this law predicts that if Kolmogorov turbulence is present in a region then the exponent of the third-order structure function in the inertial range has to be exactly $\alpha_3=1$. However, the 4/5-law is not fully verified, since \citet{Kolmogorov1991b} used several major simplifications to obtain it and thus, the 4/5-law is not mathematically proved yet. However, the MWISP sample serves as a laboratory to test this Kolmogorov hypothesis: from a large sample of molecular clouds we found that for $p=3$ $\alpha_{\rm noise,3}=1.0038\approx 1$, which confirms both the Kolmogorov 4/5-law and the exactness (from the mathematical point of view) of our algorithm and of the Kolmogorov theory of turbulence. 

It is of fundamental importance to test Kolmogorov 4/5 hypothesis using a large sample of data. In laboratory experiments it is difficult to repeat the same experiment many times modifying the conditions to produce a large set of distinct turbulent data, e.g. in tank turbulence the time and frequency used to generate turbulence is important, and a pre-designed experiment can take one whole day to carry out. Nonetheless, modifying the conditions to produce a large ensemble/set $\mathcal[D]$ of different data is a challenging task. Because of this reason, astrophysical observational data and simulations present an unique opportunity to create or measure the necessary large ensemble to probe the Kolmogorov 4/5 law or other properties of turbulence. The MWISP sample which contains 103517 clouds provides an ideal dataset to test the properties of turbulence and the predictions of current theories. We have found thus, that for the MWISP dataset $\alpha_3\approxeq 1$ which implies also that $\alpha_{\rm noise,3}\approxeq 1$ which implies that both Kolmogorov and Burgers turbulence are present in molecular clouds, at least, in the MWISP large sample. Next, we will present a model of how Burgers and Kolmogorov turbulence affecting each other as multiplicative noise.

\subsection{A semi-analytical model for the correlation function and the structure function: multiplicative Kolmogorov-Burgers noise}

In Paper II, we studied the correlation functions of the Huygens region using MUSE data from the ESO VLT. Here we are generalising fields with a smaller size in pixels but representative of the Milky Way population of molecular clouds. We present now a model that justifies the assumption of multiplicative noise. We model turbulence in a cloud through

\begin{equation}
	u=U_0+\delta u
\end{equation}

\noindent where $U_0$ is a mean field or background $U_0=U_0(x,y,z)$ and $\delta u$ a perturbation that does not need to be small. Now, if two processes $u_1$ and $u_2$ interact they can do it in different manners, however given the power-law form of the structure functions in the inertial range multiplicative noise is an attractive option to consider, unlike additive noise, Let $u_1$ and $u_2$ be two processes that interact as multiplicative noise, thus we have the resulting field $u'$:

\begin{equation}
	u'=U_1U_2+U_1\delta u_2+ U_2\delta u_1+ \delta u_1\delta u_2
\end{equation}

Taking the ensemble average we have:

\begin{equation}
	<u'>=<U_1U_2>+<U_1\delta u_2>+ <U_2\delta u_1><\delta u_1\delta u_2> \label{eq:equp}
\end{equation}

\noindent the first term of the previous equation correspond to mutual amplification of the fields through interaction; nevertheless the mean fields just interact where they overlap; e.g. consider a circle and a chord, then the only interaction points will be the two points where the chord intersects the circle. This possible explains with an analogy the interaction of a shock with a large structure. The second and third term in Equation (\ref{eq:equp}) explain that the random stochastic component of each field modifies and interacts with the background of each other. The last term means that even the stochastic components interact with each other as multiplicative noise. It is easy to prove from Eq..  (\ref{eq:equp}) itself that the structure functions scale the same as $<u'>$:

\begin{equation}
	S_p(\delta{\bf r})= <|(u_1u_2)({\bf r})-(u_1u_2)({\bf r}+\delta{\bf r})|^p> \label{eq:eqmn}
\end{equation}

Thus the exponents of the power laws in the inertial range just add  each other after expanding the binomial for p even. Something similar occurs for odd $p$. Thus, it is justified that if Burgers turbulence and Kolmogorov turbulence are present affecting each other as multiplicative noise then the exponent is $\alpha_{\rm noise,KB}=1+2/3$. The lower theoretical limit is $1+1/3$ which approximates the case when $\alpha_1=\alpha_{\rm SL,1}$, i.e. when the exponent of the first order structure function coincides with  the predictions of the \citet{She1994} model. We chose this theoretical lower-limit intentionally because the value of $\alpha_1$ predicted by the \citet{She1994} model is very low, we have found that the actual value of $\alpha_1$ is actually around 0.6x, more similar to a value of $2/3$, see Paper II. We have found indicators that both Kolmogorov and Burgers turbulence are present in the Huygens region. From Eq. (\ref{eq:eqmn}), it follows that as result of both types of turbulence can actually interact as multiplicative noise.\footnote{Equation (\ref{eq:eqmn}) is more general being multiplicative noise a particular case of it} In Appendices \ref{sec:secA} and \ref{sec:secB} we present a model to prove that this has been found found before implicitly for the Huygens region, see Paper I and Paper II.

\subsection{Further Comparison with the Larson law}

Several authors have assumed that $p$ could be pulled out of the ensemble average and interpreted the resulting scaling law as an indicator of turbulence that correlates with the radius of the clouds that he analysed. However, they used also the velocity dispersion $\sigma$ as the ordinate of the correlation. This is arguable, since after all, one of the possible interpretations of $\sigma$ is that it represents the standard deviation of the PDF of the LOS velocity of his analysed clouds. Since the standard deviation just expands the central region of the velocity PDF, see figure 2 in Paper II, it misses the heavy tails of the PDF which contributes substantially to the slope of the Kolmogorov structure functions, consult carefully Paper I where we studied this in detail. In Paper I we found that if the heavy tails are not taking into account the structure functions fail to detect turbulence since in such a case its exponent in the inertial range is only 0.5566, below the Kolmogorov limit $a_K=2/3$.

Another rigorous interpretation of $\sigma$ from the theory of turbulence is that it measures the Eulerian dispersion \'a la Statistical Mechanics (as in diffusion of particles in a flow),  amongst the velocities of the clouds, see \citet{Babiano1985,Babiano1990,Foussard2017}  for a rigorous definition of the longitudinal and transverse structure functions and for the physical theory of the dispersion function. In other words, $\sigma$ in the Larson law measures statistically through a single numerical value the relative difference of Eulerian velocities of parcels at different separation displacements $\delta r$. Hence, A major reservation/caveat of using $\sigma$ in an Eulerian context, unlike Kolmogorov structure functions, is that $\sigma$ evaluates this through a single number for all separation distances, which is hard to interpret without developing a detailed analytical model. Thence, another theoretical possibility is that Larson's relationship $\sigma([\text{km$\,$ s$^{-1}$}])=1.10 R^{0.38}\text{[pc]}]$, measures the smoothness of the velocity variations for all the flow in the cloud. A coefficient of 0.38 is rather low and implies theoretically clouds with quiescent relative variations in their differences of Eulerian velocities for all distances, see also Paper II. So, this also place in question the turbulence connection claimed by some authors. In other papers, authors took the square root of  the velocity dispersion and claimed, comparing it with the square root of structure function that the relationship implied turbulence. However, this steps are not mathematically conclusive, it might been mere chance since we have found that the exponent of $S_2$ is close to 0.74--0.76. However, our approach presented in Sections  \ref{sec:sec4.2} and \ref{sec:sec4.3} are  alternative explanations for the origin of the Larson's law.

However, our analysis reckons that there is no single total-power (total kinetic energy per unit mass) for a single representative length; thus, the second possibility, that Larson law measures the Eulerian relative variation of the velocity globally as a measure of turbulence has to be constrained: in Paper I we demonstrated that if only the central part of the velocity PDF (the one expanded by the standard deviation or velocity dispersion) the exponent of the structure function for the Huygens region in the inertial range is only $a_{trimmed}=0.5566$ very close to the values of 0.5 found by \citet{Solomon1987,Heyer2004,Heyer2009} and within the 20\% of uncertainty found by \citet{Heyer2009}, whereas if the properly filtered data that includes all the information of the turbulent field including the tail the exponent is $a_{\rm true}=0.7287$--0.7668, indicating turbulence between the Kolmogorov and Burgers regimes, see \citet{Boldyrev2002}. Thus, it might be that the Larson law actually measures turbulence  but in an incomplete trimmed manner because he used the velocity dispersion that only spans the central part of the velocity PDF and neglects the heavy tails which contribute significantly to the turbulence, analyse figure 3 in Paper II and table 1 in Paper I. Notice, however that our exponents mentioned above are values for the exponents of the second-order Kolmogorov structure functions whereas the value of 0.5 found by the mentioned authors is the value of the radius-velocity-dispersion correlation and there is not direct connection formally except the ones that we have explained in this Subsection.

\section{Conclusions} \label{sec:sec6}

We have found that the real correlation between a representative length $D$  of a molecular cloud and the total power $k_1$, $k_2$ and $k_3$ shows the real state of turbulence in molecular clouds. The scenario is more complicated than the scenario posed by the Larson law as expected, see also \cite{Heyer2009} who found deviation of up to 20\% from the Larson law.

Our novel method allows to diagnose the turbulence of (demi-) spherical clouds, filamentary clouds and also clouds with irregular morphology. Indeed, it allows to find the correlation for any morphology, for instance, for databoxes of high resolution of turbulence filled completely or not, i.e. for simulations that contain molecular clouds with realistic morphologies and with a high resolution. We have shown that for this sample $\alpha_3\approx 1$ finding thus a scaling similar to the one predicted by \citet{Kolmogorov1991b} in his 4/5-law.

We have shown that the Larson Law allows to find a correlation for turbulence that is simple but not sufficient to diagnose the actual state of the turbulence in molecular clouds of all sizes. Given that the Larson law correlates the radius of a cloud and the velocity dispersion his correlation just measures constrained turbulence since the velocity dispersion $\sigma$ is only the standard deviation of the PDF of the velocity, see figure 2 in Paper II. Thus, the improved exponent of the Larson Law \citep{Solomon1987,Heyer2004,Heyer2009}, with exponent 0.5, is very similar to the exponent of the second-order structure function when calculated within $-1\sigma$---$1\sigma$ limits see figure 3d and 4d in Paper I and also table 1 in Paper I. Thus, the Larson law misses the extremely important contribution of the heavy tails of the velocity PDF which corresponds to high velocities and large zones where violent turbulence occurs, see figure 3 and table 1 in Paper II. In a future paper we will analyse these issues in more detail through a mathematical model. Differently, we have proposed  alternatives derivations of Larson-like laws in Sections \ref{sec:sec4.2} and \ref{sec:sec4.3}.

In turn, our novel method takes into account a fundamental relationship between the representative distance $D$ and the p-th order total power $k_p$ and takes, hence, in consideration the full velocity PDF including the heavy tails, see Equations (\ref{eq:eqD2D}), (\ref{eq:eqD3D}), (\ref{eq:eqkp3D}), (\ref{eq:eqkp2D}),  (\ref{eq:eqSpD}) and Table
 \ref{tab:tab1}.
 
Furthermore, our analysis suggests that both Kolmogorov and Burgers turbulence are present in molecular clouds interacting as multiplicative noise to each other, see Section \ref{sec:sec5} and Appendices \ref{sec:secA} and \ref{sec:secB}.

\section*{Acknowledgements}

We thank the MWISP team for making available the data analysed in this publication. We also thank our anonymous reviewer who helped to improve this paper substantially. This paper was written in memory of Professor JVAC and  also of late Professor Vladimir Zeitlin of UPMC, France.

\section*{Data Availability}

 The data used in this publication was provided by MWISP database service available at https://doi.org/10.57760/sciencedb.273519. The dataset was obtained partly by the following authors Ji Yang, Qing-Zeng Yan, Yang Su, et al. MWISP Data Release 1[DS/OL]. V1. Science Data Bank, 2025[2026-09-02]. https://cstr.cn/31253.11.sciencedb.27351. CSTR:31253.11.sciencedb.27351 and Ji Yang, Qing-Zeng Yan, Yang Su, et al. MWISP Data Release 1[DS/OL]. V1. Science Data . DOI:10.57760/sciencedb.27351.
 
 Our own data is available under request for revision or collaboration.



\bibliographystyle{mnras}
\bibliography{bibliography} 

@article{Andre2014,
	author={Andr\'e, P. and others},
	title={From filamentary networks to dense cores in molecular clouds: toward a new paradigm for star formation},
	journal={Protostars and Planets VI},
	fjournal={University of Arizona Press},
	volume=27,
	pages={27--51},
	year=2014,
}

@article{Anorve-Zeferino2009,
author={Anorve-Zeferino, G. A. and others},
title={On the X-ray emission from massive star clusters and their evolving superbubbles – II. Detailed analytics and observational effects},
journal={MNRAS},
fjournal={Monthly Notices of the Royal Astronomical Society},
volume=394,
pages={1284-1306},
year=2009,
}

@article{Anorve-Zeferino2016,
	author={Anorve-Zeferino, G. A.},
	title={Gravitational and mass distribution effects on stationary superwinds},
	journal={MNRAS},
	fjournal={Monthly Notices of the Royal Astronomical Society},
	volume=463,
	pages={84-101},
	year=2016,
}

@article{Anorve-Zeferino2019,
author={Anorve-Zeferino, G. A.},
title={An analysis of the turbulence in the central region of M 42 through structure functions},
journal={MNRAS},
fjournal={Monthly Notices of the Royal Astronomical Society},
volume=483,
pages={704-710},
year=2019,
}

@article{Anorve-Zeferino2023,
author={Anorve-Zeferino, G. A.},
title={An analysis of the turbulence in the central region of the Orion Nebula (M42) – II. Homogeneity and power-spectrum analyses},
journal={MNRAS},
fjournal={Monthly Notices of the Royal Astronomical Society},
volume=522,
pages={6276-6294},
year=2023,
}

@article{Anorve-Zeferino2026,
	author={Anorve-Zeferino, G. A. and others},
	title={A comparison  and analysis of algorithms for calculating structure functions: new convergence results},
	journal={JFM},
	fjournal={Journal of Fluid Mechanics},
	year=2026,
}

@article{Antonia2000,
	author={Antonia, R. A. and Pearson, B. R. and Zhou, T.},
	title={Reynolds number dependence of second-order velocity structure functions},
	journal={Phys. of Fluids},
	fjournal={Physics of Fluids},
	volume=11,
	pages={3000-3006},
	year=2000,
}

@article{Antonia2004,
	author={Antonia, R. A. and others},
	title={Similarity solution of temperature structure functions in decaying homogeneous isotropic turbulence},
	journal={Phys. Review E},
	fjournal={Physics Review E},
	volume=69,
	pages={01635},
	year=2004,
}

@article{Arthur2016,
author={Arthur, S. J. and Medina, S.-N X. and Henney, W. J.},
title={Turbulence in the ionized gas of the Orion nebula},
journal={MNRAS},
fjournal={Monthly Notices of the Royal Astronomical Society},
volume=463,
pages={2864-2883},
year=2016,
}

@article{Babiano1985,
author={Babiano, A. and Basdevant, C. and Sadourny, R.},
title={Structure Functions and Dispersion Laws in Two-Dimensional Turbulence},
journal={JAS},
fjournal={Journal of Atmospheric Sciences},
volume=42,
pages={941-949},
year=1985,
}

@article{Babiano1990,
	author={Babiano, A. and others},
	title={Relative dispersion in two-dimensional turbulence},
	journal={JFM},
	fjournal={Journal of Fluid Mechanics},
	volume=214,
	pages={537-557},
	year=1990,
}

@article{Batchelor1949,
author={Batchelor, G. K.},
title={The Role of Big Eddies in Homogeneous Turbulence},
journal={Proc. Royal Soc. Lon. Series A},
fjournal={Proceedings of the Royal Society of London, Series A},
volume=195,
pages={513-532},
year=1949,
}

@article{Batchelor1951,
author={Batchelor, G. K.},
title={Pressure fluctuations in isotropic turbulence},
journal={Math. Proc. Cam. Phil. Soc.},
fjournal={Mathematical Proceedings of the Cambridge Philosophical Society},
volume=47,
pages={359-374},
year=1951,
}

@article{Benzi1993,
author={Benzi,R and Ciliberto, S. and Tripiccione, R. and others},
title={Extended self-similarity in turbulent flows},
journal={Phys. Rev. E},
fjournal={Physical Review E},
volume=48,
pages={29-32},
year=1993,
}

@article{Biferale2025,
	author={Birerale, L. and others},
	title={Particle trapping in three-dimensional fully developed turbulence},
	journal={Phys.Fluids},
	fjournal={Physic of Fluids},
	volume=17,
	pages={ 021701},
	year=2025,
}

@article{Blake1987,
	author={Blake, G. A. and others},
	title={Molecular abundances in omc-1: the chemical composition of
	interstellar molecular clouds and the influence of
	massive star formation},
	journal={ApJ},
	fjournal={The Astrophysical Journal},
	volume=315,
	pages={621-645},
	year=1987,
}

@article{Boisse1990,
	author={Boiss\'e, P.},
	title={Radiative transfer inside clumpy media: the penetration of UV photons inside molecular clouds},
	journal={A\&A},
	fjournal={Astronomy and Astrophysics},
	volume=228,
	pages={483-502},
	year=1990,
}

@article{Boldyrev2002,
author={Boldyrev, S.},
title={Kolmogorov-Burgers model for star forming turbulence},
journal={ApJ},
fjournal={The Astrophysical Journal},
volume=569,
pages={841-845},
year=2002,
}

@article{Bouchaud1995,
author={Bouchaud, J. P. and M\'ezard, M. and Parisi, G.},
title={Scaling and intermittency in Burgers' turbulence},
journal={Phys. Rev. E},
fjournal={Physical Review E},
volume=52,
pages={3656-3690},
year=1995,
}

@article{Brand1993,
	author={Brand, J. and Blitz, L.},
	title={The velocity field of the Galaxy},
	journal={A\&A},
	fjournal={Astronomy \& Astrophysics},
	volume=257,
	pages={67--90},
	year=1993,
}

@article{Brucy2020,
	author={Brucy, N. and others},
	title={Large-scale Turbulent Driving Regulates Star Formation in High-redshift Gas-rich
	Galaxies},
	journal={ApJL},
	fjournal={The Astronomical Journal Letters},
	volume=896,
	pages={L34, 8 pp},
	year=2020,
}

@article{Brucy2023,
	author={Brucy, N. and others},
	title={Large-scale turbulent driving regulates star formation
	in high-redshift gas-rich galaxies
	II. Influence of the magnetic field and the turbulent compressive fraction},
	journal={A\&A},
	fjournal={Astronomy and Astrophysics},
	volume=675,
	pages={A144},
	year=2023,
}

@article{Brunt2009,
	author={Brunt, C. M. and Heyer, M. H. and Mac Low, M.-M.},
	title={Turbulent driving scales in molecular clouds},
	journal={A\&A},
	fjournal={Astronomy and Astrophysics},
	volume=504,
	pages={883--890},
	year=2009,
}

@article{Brunt2004,
author={Brunt, C. M. and Mac Low, M.-M.},
title={Modification of projected velocity power spectra by density inhomogeneities in compressible supersonic turbulence},
journal={ApJ},
fjournal={The Astrophysical Journal},
volume=604,
pages={196-212},
year=2004,
}

@book{Champeney1973,
author={Champeney, D. C.},
title={Fourier transforms and their applications},
edition={2nd},
publisher={Academic Press},
place={London},
pages={68-76},
year=1973,
}

@article{Clark2019,
	author={Clark, P. C. and others},
	title={Tracing the formation of molecular clouds via [C II], [C I], and CO
	emission},
	journal={MNRAS},
	fjournal={Monthly Notices of the Royal Astronomical Society},
	volume=486,
	pages={4622-4637},
	year=2019,
}

@article{Clark2012,
	author={Clark, P. C. and Glover Simon, C. O and Klessen, R. S.},
	title={TreeCol: a novel approach to estimating column densities
	in astrophysical simulations},
	journal={MNRAS},
	fjournal={Monthly Notices of the Royal Astronomical Society},
	volume=420,
	pages={745-756},
	year=2012,
}

@article{Clerc2019,
author={Clerc, N. and others},
title={Towards mapping turbulence in the intra-cluster medium I. Sample variance in spatially-resolved X-ray line diagnostics},
journal={A\&A},
fjournal={Astronomy and Astrophysics},
volume=629,
pages={A143},
year=2019,
}

@article{Cucchetti2019,
	author={Cucchetti, E. and others},
	title={Towards mapping turbulence in the intra-cluster medium II. Measurement uncertainties in the estimation of structure functions},
	journal={A\&A},
	fjournal={Astronomy and Astrophysics},
	volume=629,
	pages={A144},
	year=2019,
}

@article{Eckhardt1999,
author={Eckhardt, B. and Schumacher, J.},
title={Structure function of passive scalars in two-dimensional turbulence},
journal={Phys. Rev. E},
fjournal={Physical Review E},
volume=60,
pages={4185-4192},
year=1999,
}

@article{Foussard2017,
author={Foussard, A. and others},
title={Relative dispersion in generalized two-dimensional turbulence},
journal={J. Fluid Mech.},
fjournal={Journal of Fluid Mechanics},
volume=821,
pages={358-383},
year=2017,
}

@book{Frisch1995,
author={Frisch, U.},
title={Turbulence: The Legacy of A. N. Kolmogorov},
publisher={Cambridge Univ. Press},
address={Cambridge, UK},
year=1995,
}

@article{Garcia-Vazquez2023,
author={Garcia-Vazquez, J. and Henney, W. J. and Castaneda, H. O.},
title={Turbulence in compact to giant H II regions},
journal={MNRAS},
fjournal={Monthly Notices of the Royal Astronomical Society},
volume=523,
pages={4202-4226},
year=2023,
}

@article{Garcia-Vazquez2026,
	author={Garcia-Vazquez, J. and Henney, W. J. and Arthur, J. S.},
	title={Recovering turbulent velocity statistics from noisy integral-field spectroscopy},
	journal={MNRAS},
	fjournal={Monthly Notices of the Royal Astronomical Society},
	volume=0,
	pages={1562G},
	year=2026,
}

@article{Goodman1993,
	author={Goodman , A. A. and others},
	title={Dense cores in dark clouds. ViIII. Velocity gradients},
	journal={ApJ},
	fjournal={The Astrophysical Journal},
	volume=406,
	pages={528-547},
	year=1993,
}

@article{Gunawardhana2020,
	author={Gunawardhana, M. L. P. and others},
	title={Stellar populations and physical properties of starbursts in the antennae
	galaxy from self-consistent modelling of MUSE spectra},
	journal={MNRAS},
	fjournal={Monthly Notices of the Royal Astronomical Society},
	volume=497,
	pages={3860--3895},
	year=2020,
}

@article{Harada2019,
	author={Harada, N. and others},
	title={Molecular-cloud-scale chemical composition. III. constraints of average physical
	properties through chemical models},
	journal={ApJ},
	fjournal={The Astrophysical Journal},
	volume=871,
	pages={238, 25 pp},
	year=2018,

}

@article{Hennebelle2012,
	author={Hennebelle, P. and Falgarone, E.},
	title={Turbulent molecular clouds},
	journal={A\&A Rev.},
	fjournal={The Astronomy and Astrophysics Review},
	volume=20,
	pages={55H},
	year=2012,
}

@article{Hennebelle2019,
	author={Hennebelle, P. and Inutsula, S.-I},
	title={On the propagation of Alfv\'en waves in the dusty interstellar
	medium},
	journal={FrASS},
	fjournal={Frontiers in Astronomy and Space Science},
	volume=6,
	pages={5H},
	year=2019,
}

@article{Hennebelle2023,
	author={Hennebelle, P. and Lebreuilly, U.},
	title={On the propagation of Alfv\'en waves in the dusty interstellar
	medium},
	journal={A\&A},
	fjournal={Astronomy and Astrophysics},
	volume=674,
	pages={A149},
	year=2023,
}

@article{Hennebelle2024,
	author={Hennebelle, P. and Brucy, N. and Colman, T.},
	title={Inefficient star formation in high Mach number environments
	I. The turbulent support analytical model},
	journal={A\&A},
	fjournal={Astronomy and Astrophysics},
	volume=690,
	pages={A43, 18 pp},
	year=2024,
}

@article{Heyer2004,
	author={Heyer, M. H. and Brunt, C. M.},
	title={The Universality of Turbulence in Galactic Molecular Clouds},
	journal={ApJ},
	fjournal={The Astrophysical Journal},
	volume=615,
	pages={L45--L48},
	year=2004,
}

@article{Heyer2009,
	author={Heyer, M. H. and Brunt, C. M.},
	title={Re-examining Larson’s scaling relationships in galactic molecular clouds},
	journal={ApJ},
	fjournal={The Astrophysical Journal},
	volume=699,
	pages={1092--1105},
	year=2009,
}

@article{Kolmogorov1991,
author={Kolmogorov, A. N.},
title={The Local Structure of Turbulence in Incompressible Viscous Fluid for Very Large Reynolds Numbers},
journal={Proc. R. Soc.  Lond. A},
fjournal={Proceedings of the Royal Society A},
volume=434,
pages={9-13},
year=1991,
}

@article{Kolmogorov1991b,
	author={Kolmogorov, A. N.},
	title={The Local Structure of Turbulence in Incompressible Viscous Fluid for Very Large Reynolds Numbers},
	journal={Proc. R. Soc.  Lond. A},
	fjournal={Proceedings of the Royal Society A},
	volume=434,
	pages={15-17},
	year=1991,
}

@article{Larson1981,
	author={Larson, R. B.},
	title={Turbulence and star formation in molecular clouds},
	journal={MNRAS},
	fjournal={Montlhy Notices of the Royal Astronomical Society},
	volume=194,
	pages={809-826},
	year=1981,
}

@article{Li2020,
	author={Li, Y. and others},
	title={CO outflow candidates toward the W3/4/5 Complex. II. Feedback from candidate
	outflows},
	journal={ApJ Suppl. Series},
	fjournal={The Astrophysical Journal Supplement Series},
	volume=251,
	pages={26, 16pp},
	year=2020,
}

@article{Ma2025,
	author={Ma, Y. and others},
	title={Examining turbulence in Galactic molecular clouds. I. A statistical analysis of velocity
	sructures},
	journal={ApJ},
	fjournal={The Astrophysical Journal},
	volume=979,
	pages={65},
	year=2025,
}

@article{Marinho2001,
	author={Marinho, E.P. and Andreazza, C.M. and L\'epine, J. R. D.},
	title={SPH simulations of clumps formation by dissipative collisions
	of molecular clouds. II. The magnetic case},
	journal={A\&A},
	fjournal={Astronomy \& Astrophysics},
	volume=379,
	pages={1123-1137},
	year=2001,
}

@book{Monin1971,
	author={Monin, A.S. and Yaglom, A.M.},
	title={Statistical Fluid Mechanics: Mechanics of Turbulence, Vol. 2},
	publisher={MIT Press},
	address={Cambridge, MA},
	year = 1971,
}

@article{Orkisz2025,
	author={Orkisz, J. H. and Kainulainen, J.},
	title={Volume densities and star formation in nearby molecular clouds},
	journal={A\&A},
	fjournal={Astronomy and Astrophysics},
	volume=697,
	pages={A20},
	year=2025,
}

@article{Peretto2013,
	author={Peretto, N. and others},
	title={Global collapse of molecular clouds as a formation mechanism
	for the most massive stars},
	journal={A\&A},
	fjournal={Astronomy and Astrophysics},
	volume=555,
	pages={A112},
	year=2013,
}

@article{Powell2010,
	author={Powell, L. C. and others},
	title={The impact of ISM turbulence, clustered star formation and feedback on galaxy
	mass assembly through cold flows and mergers},
	journal={Proc.IAU Symposium},
	fjournal={Proceedings IAU Symposium},
	volume=277,
	pages={234P},
	year=2010,
}

@article{Schumacher1999,
author={Schumacher, J. and Eckhardt, B.},
title={Magnetic field correlations in kinematic two-dimensional magnetohydrodynamic turbulence },
journal={Phys. Plasmas},
fjournal={Physics of Plasmas},
volume=6,
pages={3477-3483},
year=1999,
}

@article{She1994,
author={She, Z.-S. and Leveque, E.},
title={Universal Scaling Laws in Fully Developed Turbulence},
journal={Phys. Rev. Lett.},
fjournal={Physical Review Letters},
volume=72,
pages={336-339},
year=1994,
}

@article{Solomon1987,
	author={Solomon, P. M. and others},
	title={Mass, luminosity, and line width relations of galactic molecular clouds},
	journal={ApJ},
	fjournal={The Astrophysical Journal},
	volume=319,
	pages={730-741},
	year=1987,
}

@article{Smith2020,
	author={Smith, R. J. and others},
	title={The Cloud Factory I: Generating resolved filamentary molecular clouds
	from galactic-scale forces},
	journal={MNRAS},
	fjournal={Monthly Notices of the Royal Astronomical Society},
	volume=492,
	pages={1594--1613},
	year=2020,
}

@article{Stewart2022,
author={Stewart, M. and Federrath, C.},
title={A new method for measuring the 3D turbulent velocity dispersion of molecular clouds},
journal={MNRAS},
fjournal={Monthly Notices of the Royal Astronomical Society},
volume=509,
pages={5237-5252},
year=2022,
}

@article{Su2019,
	author={Su, Y. and others},
	title={The Milky Way imaging scroll painting (MWISP): project details and initial results from the galactic longitudes of 25.8-49.7},
	journal={ApJ Suppl. Series},
	fjournal={The Astrophysical Journal Supplement Series},
	volume=240,
	pages={9S, 21 pp},
	year=2019,
}

@article{Tang2018,
	author={Tang, X. D. and others},
	title={Kinetic temperature of massive star-forming molecular clumps
	measured with formaldehyde. III. The Orion molecular cloud 1},
	journal={A\&A},
	fjournal={Astronomy \& Astrophysics},
	volume=609,
	pages={A16},
	year=2018,
}

@article{vonHoerner1951,
author={von H\"orner, S.},
title={Eine Methode zur Untersuchung der Turbulenz der interstellaren Materie. Mit 10 Textabbildungen},
journal={ZA},
fjournal={Zeitschrift f\"ur Astrophysik},
volume=30,
pages={17-64},
year=1951,
}

@article{Wandzura1981,
	author={Wandzura, S. M.},
	title={Systematic corrections to quadratic approximations por power-law structure functions: the $\delta$ expansion},
	journal={J. Opt.  Soc. Am.},
	fjournal={Journal of the Optical Society of America},
	volume=71,
	pages={321-326},
	year=1981,
}

@article{Weilbacher2015,
author={Weilbacher, P. and Monreal-Ibero,, A. and Kollatschny, W. and others},
title={A MUSE map of the central Orion Nebula (M 42)},
journal={A\&A},
fjournal={Astronomy \& Astrophysics},
volume=582,
pages={A114},
year=2015,
}

@article{Wang2023,
	author={Wang, C. and others},
	title={The Molecular Clouds in a Section of the Third Galactic Quadrant: Observational
	Properties and Chemical Abundance Ratio between CO and its Isotopologues},
	journal={ApJ},
	fjournal={The Astrophysical Journal},
	volume=166,
	pages={121, 18 pp},
	year=2023,
}

@article{Whitehouse2006,
	author={Whitehouse, S. C. and Bate, M. R.},
	title={The thermodynamics of collapsing molecular cloud cores using smoothed
	particle hydrodynamics with radiative transfer},
	journal={MNRAS},
	fjournal={Monthly Notices of the Royal Astronomical Society},
	volume=367,
	pages={32-38},
	year=2006,
}

@article{Xie2021,
	author={Xie, J.-H.},
	title={Universal scaling laws in fully developed turbulence},
	journal={Act. Mech. Sin.},
	fjournal={Acta Mechanica Sinica},
	volume=37,
	pages={47-52},
	year=2021,
}

@article{Yang2026,
author={Yang, J. and others},
title={The Milky Way Imaging Scroll Painting Survey: Data Release 1 },
journal={APJS},
fjournal={The Astrophysical Journal Supplement Series},
volume=282,
pages={65},
year=2026,
}

@article{Yuang2021,
	author={Yuang, L. and others},
	title={A morphological classification of 18,190 molecular clouds identified in 12CO Data from the MWISP survey},
	journal={ApJ Suppl. Series},
	fjournal={The Astrophysical Journal Supplement Series},
	volume=257,
	pages={51Y, 19 pp},
	year=2021,
}

@article{Zhou2025,
	author={Zhou, X.  and others},
	title={Molecular gas distribution toward the inner and outer Galaxy revealed by MWISP—
	The galactic longitude 45$^\circ$–60$^\circ$ and 120$^\circ$–130$^\circ$},
	journal={AJ},
	fjournal={The Astronomical Journal},
	volume=170,
	pages={239},
	year=2025,
}

@article{Zhou2026,
	author={Zhou, X.  and others},
	title={Statistical properties of molecular clouds in the Milky Way: insights from
	three-isotopologue CO observations of the MWISP project},
	journal={APJS},
	fjournal={The Astrophysical Journal Supplement Series},
	volume=285,
	pages={53},
	year=2026,
}



\begin{appendix}
\section{A semi-analytical model of Kolmogorov-Burgers turbulence} \label{sec:secA}

In Paper II, we calculated, up to the eighth order, the transverse structure functions  of the Huygens region corresponding of MUSE LOS centroid velocity maps measured by \citet{Weilbacher2015}. We have analysed in detail H$\alpha$, [N II] 6584, [S II] 6731 and [O III] 5007 LOS centroid velocity maps of the Huygens region.  We have found that for the [N II] 6584 and [S II] 6731 lines $\alpha_{2}=0.72$--0.84. So there is good agreement between $\alpha_{\rm noise}=\alpha-1$  for the MWISP sample and the exponents reported in Papers I and II. However, in Paper II we find that for $p=2$, $\alpha_{\rm 2}=0.7281$ for the H$\alpha$ line and $\alpha_3\approx 0.84$ or the [N II] 6584 and [S II] 6731 lines. However for the MWISP sample we find $\alpha_{\rm noise, 3}=2.0176-1\approx 1$. This is a very remarkable finding since it proves the 4/5 \citet{Kolmogorov1991b} law.

We find that the higher-order transverse structure functions of all MUSE maps differ almost only by a multiplicative factor from the second-order transverse structure function. The only exception are the 7-th and 8th order structure functions of the [O III] 5007. However, in Paper II, we demonstrated that the turbulence in the gas traced by the [O III] 5007 line is already decaying and because of that its 2nd, 6-th, 7-th and 8-th transverse structure functions have small exponents in the interval corresponding to the  inertial range (pseudo inertial range in this case). The invariant scaling for the transverse structure functions that we found is similar to the invariant scaling occurring in Burgers turbulence also known as burgulence. The power-law exponents that we found for the inertial ranges coincide closely to the exponents derived by \citet{Boldyrev2002} for the second-order transverse structure function according to his Kolmogorov-Burgers model of turbulence, $\alpha_{\rm Bol}=0.74$--0.76. Thus, it is plausible that more than one type of turbulence is determining the statistical properties of the Huygens region and also in the MWISP sample. In the case of the \cite{Boldyrev2002} model, we have  at least two physical processes involved,  a combination of the physics of Kolmogorov and Burgers turbulence in the context of the scaling model of \citet{She1994}. Because of the latter, the model of \citet{Boldyrev2002} predicts that the higher-order structure functions will have much higher exponents than the second-order structure function, i.e. his model does not reproduce the invariant scaling that we found in Papers II because \citet{Boldyrev2002} chose the scaling of \citet{Kolmogorov1991} turbulence instead of that of Burgers turbulence. Here we will try to explain such invariant scaling using physically motivated parametrisations of the normalised correlation functions that will make the exponents for the power-laws characteristic of Kolmogorov and Burgers turbulence enter into the modelling or well, make the power-law for  burgulence explicit in the modelling and the physics of a Kolmogorov-like forward cascade be implicitly incorporated into the modelling. 

In Paper II, we showed that the even-order  $k_p$-normalised weighted p-th order transverse structure functions can be written as

\begin{equation}
	S_{p,{\rm n}}^{\rm w}(\delta r)= 1 + \mathcal{C}_{\rm p,{\rm n}}^{\rm w}(\delta r); \label{eq:eqnormSp}
\end{equation}

\noindent where the subscript n indicates normalisation by $k_p$, the superscript w indicates that the functions where calculated using a weighted scheme that takes advantage of the full resolution of the uniform grid over which the flow is defines and makes the results exact up to machine numerical error (see figure 5 in Paper I and see Paper II for a definition of the weights) and $\mathcal{C}_{\rm p}$ is a normalised combination of sums and subtractions of binomially weighted p-th order correlation functions, see again Paper II. The binomial weighting enters into the equation after expanding the binomial in the argument of the transverse structure functions for even $p$, $[u({\bf r})-u({\bf r}+\delta {\bf r})]^p$. $\mathcal{C}_{p,{\rm n}}^{\rm w}$ is in general a negative function. For $p=2$, equation (\ref{eq:eqnormSp}) reduces to

\begin{equation}
	S_{2,{\rm w}}^{\rm w}(\delta r)= 1 - C_{\rm n}^{\rm w}(\delta r). \label{eq:eqnormS2}
\end{equation}

\noindent where $C_{\rm n}^{\rm w}(\delta r)$ is the usual but normalised (circular) correlation function. In what follows we will rescale the variable $\delta r$ in the correlation functions substituting it by $\delta r/D$ such that the correlation functions vanish after $\delta r/D$  is larger than 1, which is very convenient for modelling the correlation functions analytically. Thus we will write $C_{p,{\rm n}}^{\rm w}(\delta r;D)$, $ C_{{\rm n}}^{\rm w}(\delta r;D)$ and $S_{p,{\rm w};D}^{\rm w}(\delta r)$ when such a rescaling is applied.

\begin{figure*}
	\includegraphics[width=0.99\columnwidth]{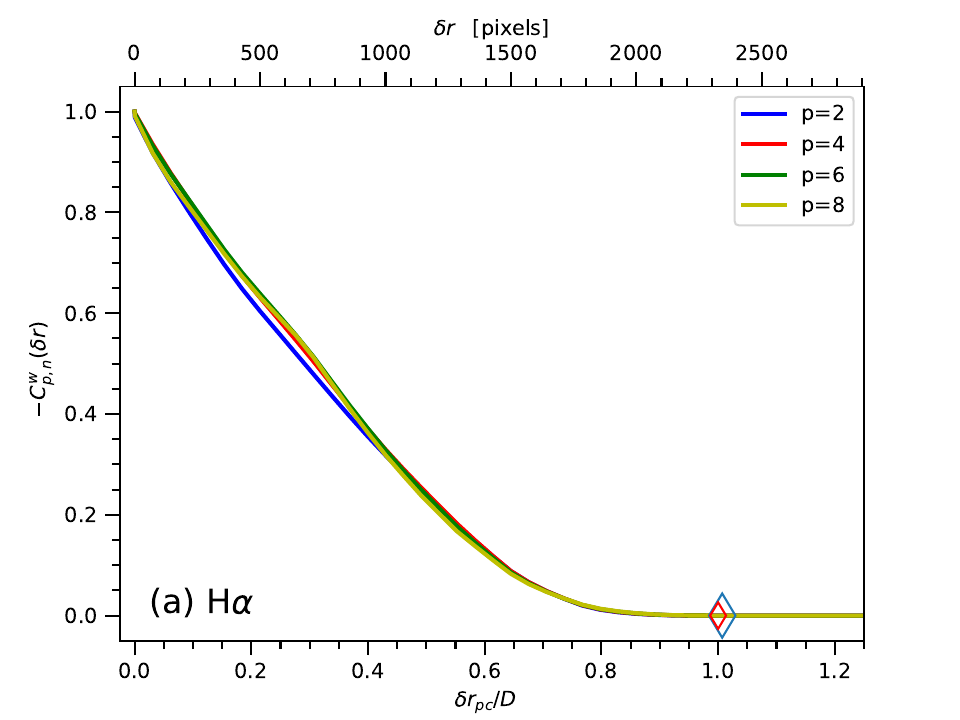}
	\includegraphics[width=0.99\columnwidth]{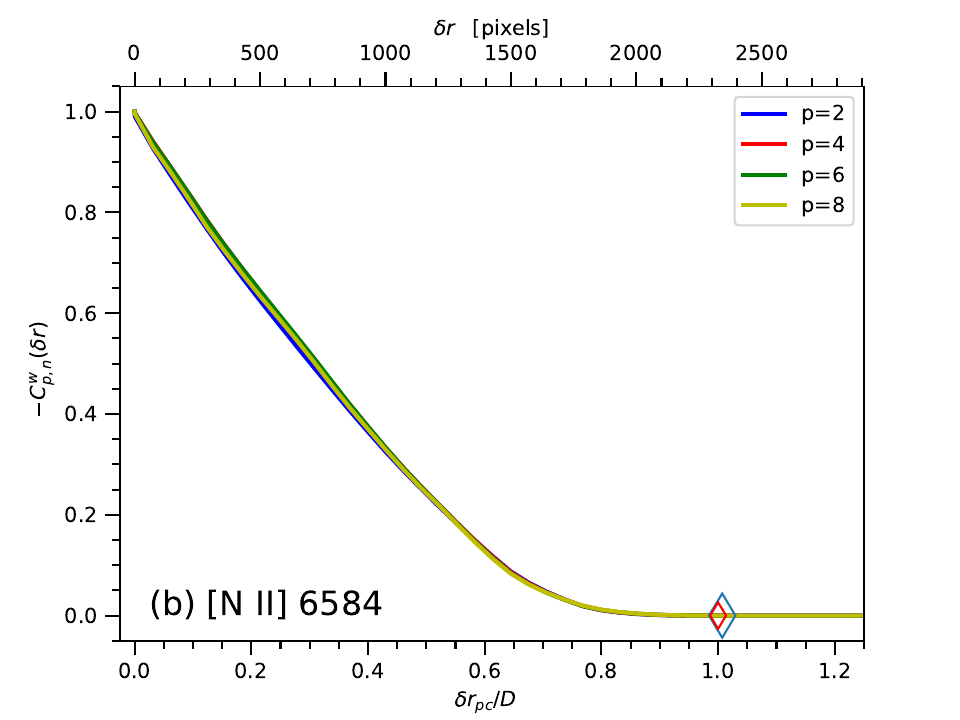}\\
	\includegraphics[width=0.99\columnwidth]{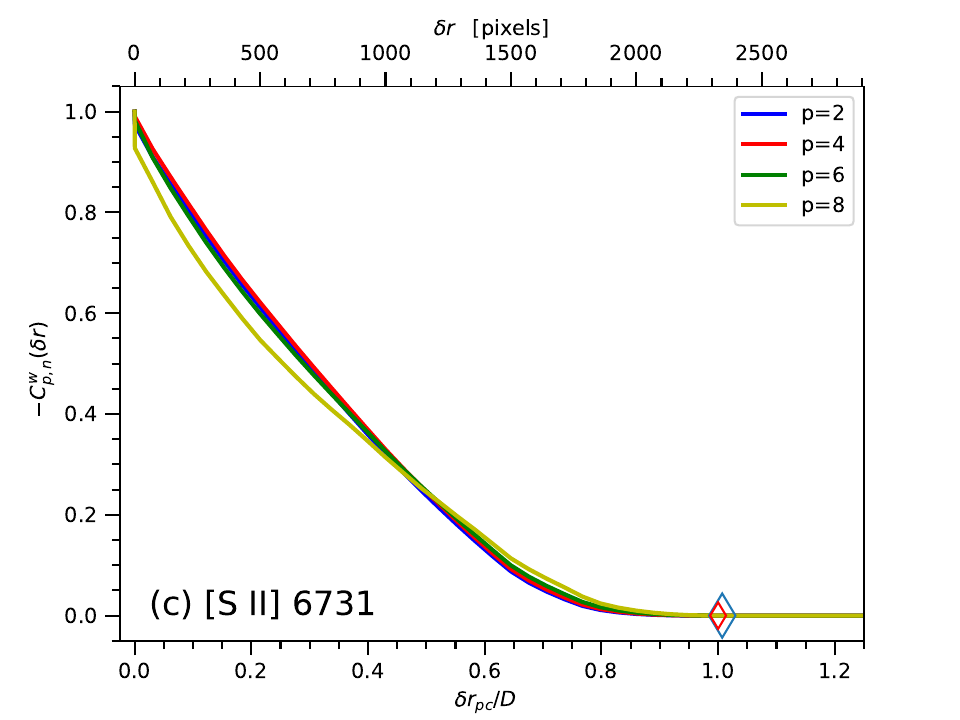}
	\includegraphics[width=0.99\columnwidth]{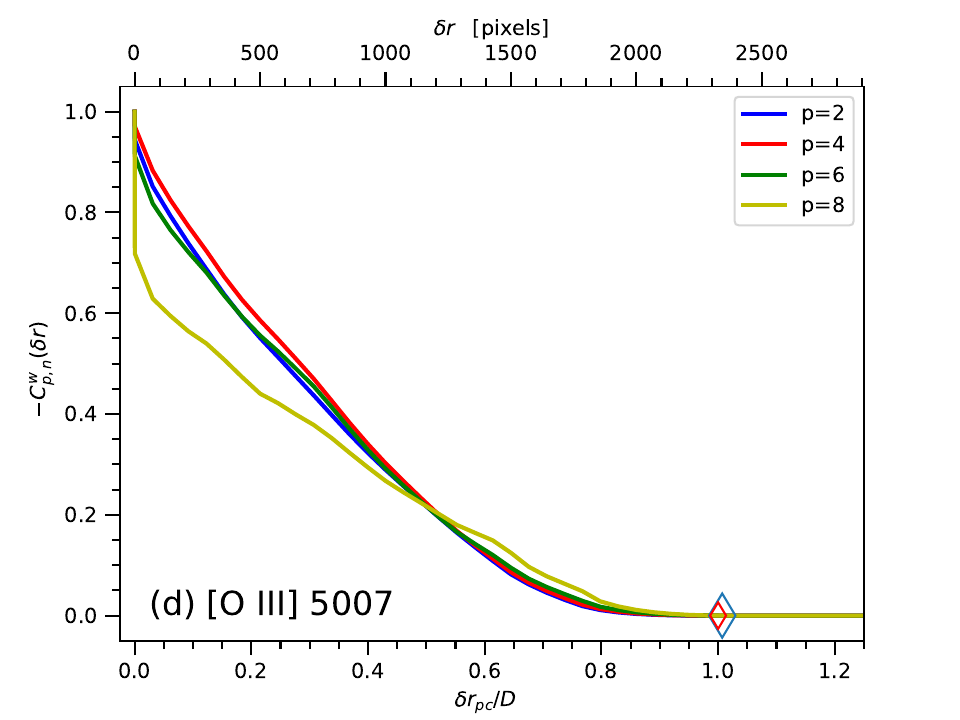}
	
	\caption{Normalised binomially weighted  even correlation functions $\mathcal{C}_{p,{\rm n}}^{\rm w}(\delta r;D)$ corresponding to the different MUSE LOS centroid velocity maps analysed Papers I and II. The  name of the spectral line to which each family of correlation functions correspond is indicated near the lower left corner. For $p=2$ we obtain the regular circular correlation function, $C^{\rm w}(\delta r;D)$. The separation distance $D$ for which the correlation function vanished is indicated by a red diamond. The diagonal of the databox that contains the maps. $L$, is indicated by a blue diamond. We have proven previously that  for $\delta r\ge D$ the correlations are zero-valued, where $D$ is the maximum linear separation of the data, which coincides with $L$ when the databox has no vanishing data in its corners.}
	\label{fig:figA1}
\end{figure*}

Now, we will follow \citet{Arthur2016} and \citet{Garcia-Vazquez2023} and we will try to find a parametrisation for the normalised correlation functions. In order to propose an accurate model for the correlation functions we first need to know their functional form. in Figure~\ref{fig:figA1}, we present the $k_p$-normalised even\footnote{The odd-order transverse structure functions and correlations functions are also very similar to their even counter-parts, so the regression curves that we will introduce here also apply for them. We just did not considered the odd-order transverse structure functions for simplicity (because they cannot be interpreted as measures of non-correlation) and also to not overpopulate the presented plots} circular correlation functions $\mathcal{C}_{p,{\rm n}}^{\rm w}(\delta r)$, up to the 8th order, for the MUSE Maps of the LOS centroid velocities of the H$\alpha$, [N II] 6584, [S II] 6731 and [O III] 5007 lines derived by \citet{Weilbacher2015}.  One can see that there are little differences amongst the binomially weighted correlation functions  $\mathcal{C}_{p,{\rm n}}^{\rm w}(\delta r)$ independently of the value of $p$. Large differences are only observed for the 8-th order correlation function of the [O III] 5007 map, which  is related to a structure function whose exponent indicates decaying turbulence.  The red diamonds and blue diamonds in Figure~\ref{fig:figA1} are placed as a reference and located respectively at the separation distance $\delta r=D=2286$ pixels  (or 0.98298 pc) after which the correlation functions vanish and at the distance  $\delta r =L$ where $L$ is the diagonal of the databox $L=2302$ pixels (or 0.9898 pc). $D$ is identical to $L$ when the corners of the databox are filled with non-vanishing data.\footnote{For a uniform Cartesian grid/databox with corners filled with non-vanishing data, the correlation functions $\mathcal{C}_{p,{\rm n}}^{\rm w}(\delta r)$, are zero-valued after $D$ equal to the diagonal of the databox, $L$. However in the MUSE maps there are missing data near the borders of the databox, particularly near to the corners, so the value of $D$  after which the correlations vanish is somewhat smaller  than $L$}

\begin{figure}
	\includegraphics[width=0.99\columnwidth]{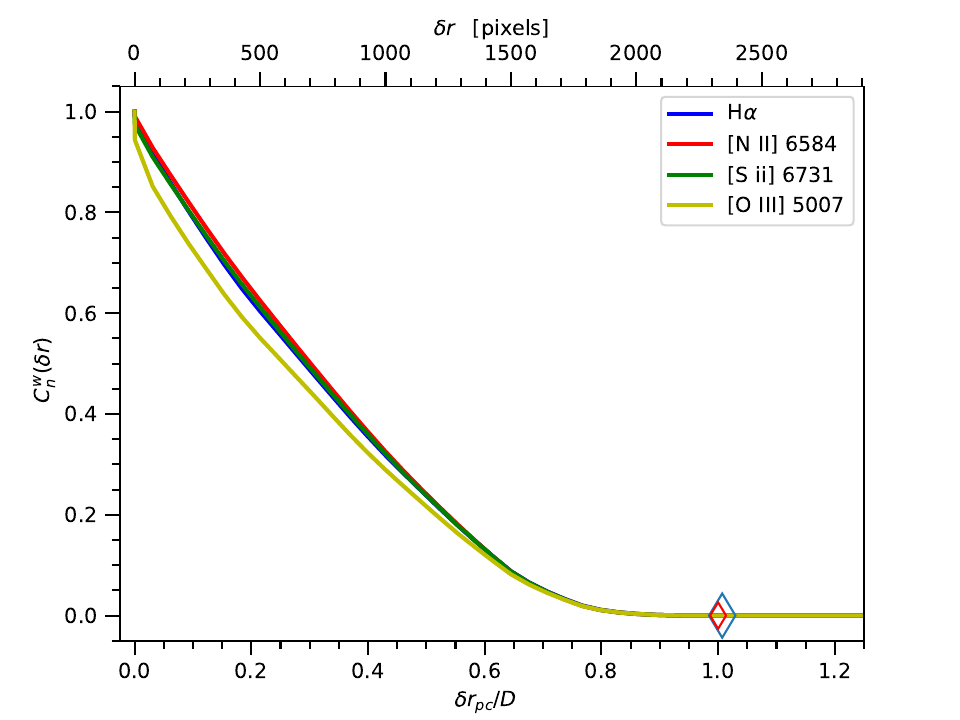}

	\caption{Normalised second-order correlation functions  $C_{\rm n}^{\rm w}(\delta r)$  for the H$\alpha$, [N II] 6584, [S II] 6731 and [O III] 5007 LOS centroid velocity maps. With exception of the one corresponding to the [O III] 5007 line, all the $C_{\rm n}^{\rm w}(\delta r)$ coincide very closely/tightly. Since in turn, the higher-order binomially weighted correlations $\mathcal{C}_{p,{\rm n}}^{\rm w}(\delta r)$ almost coincide with their respective $C_{\rm n}^{\rm w}(\delta r)$. i.e. for each spectral line, a single universal model  may be proposed for all the correlation functions corresponding the  H$\alpha$. [N II] 6584 and [S II] 6731  MUSE LOS centroid velocity maps of the Huygens region. }
	\label{fig:figA2}
\end{figure}

Thus, through Figure~\ref{fig:figA2} our analysis suggest that we can propose a single individual analytical model for all $C_{p,{\rm n}}^{\rm w} (\delta r)$ for each map that we analysed --excepting the [O III] 5007 map-- since the $C_{p,{\rm n}}^{\rm w} (\delta r)$'s are very similar to each other. However a crucial finding, is that the model for the correlation functions for the MUSE maps of the Huygens region is more universal than this. In Figure~\ref{fig:figA2} we present the normalised circular correlation functions, $C_{\rm n}^{\rm w}(\delta r)$ corresponding to the different maps that we analysed, i.e. for the LOS centroids of  the H$\alpha$, [N II] 6584, [S II] 6731 and [O III] 5007 spectral lines. One can see that with exception of the [O III] line, the circular correlation functions are very similar to each other. Thus, a single universal analytical model independent of $p$ can be proposed for the normalised correlation functions $\mathcal{C}_{p,{\rm n}}^{\rm w}(\delta r;D)$ of all the MUSE maps. This is a characteristic of  the type of turbulence ongoing in the Huygens region of the Orion Nebula. The exception is the correlation function corresponding to the [O III] 5007 map. 

Thus. the correlation functions (at least for the H$\alpha$, [N II] 6584 and [S II] 6731 maps) have a universal behaviour representative of the type of turbulence ongoing in the nebula, a turbulence in which the normalised higher-order structure functions have almost the same functional form than that of the normalised second-order structure functions, similarly to what occurs in Burgers turbulence. According to the overall functional form of the correlation functions that we found, see Figures~\ref{fig:figA1}~and~\ref{fig:figA2}, a decreasing exponential function might be, at first glance, a good choice. However, because of the knee feature of the structure functions which is a product of the functional form of the correlation function for large $\delta r$ and because of the convergence to the flat plateau which is produced by the vanishing of the correlation functions for $\delta r\ge D$ and because the main stem  of the correlation function deviates somewhat from an exponential function, this model choice must be discarded since it is not mathematically accurate enough. A solution to diminish the deviations, would be to modify the exponential model adding an exponent $m$ to the argument of the decaying exponential, for instance if $m=2$ we would have a Gaussian distribution. The model proposed by \citet{Garcia-Vazquez2023} introduced this  category of models, the difference is that they used a base 2 instead than the Euler number, $e$. We find that such a model type fits with good accuracy the correlation functions, we found that a model of the form\footnote{In the formula below, both $\delta r$ and $\delta r_0$ have been normalised by $D$}

\begin{equation}
	C_{\rm  n, model_1}^{\rm w}(\delta r;D)=a\exp[(-\delta r/\delta r_0)^m]
\end{equation}

\begin{figure*}
	\includegraphics[width=0.99\columnwidth]{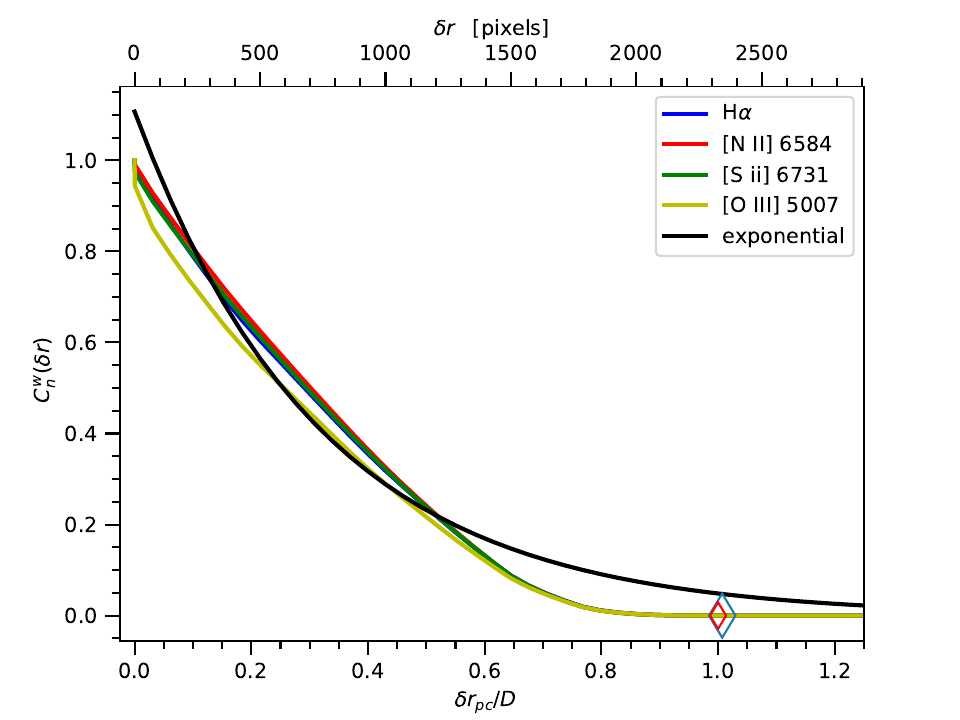}
	\includegraphics[width=0.99\columnwidth]{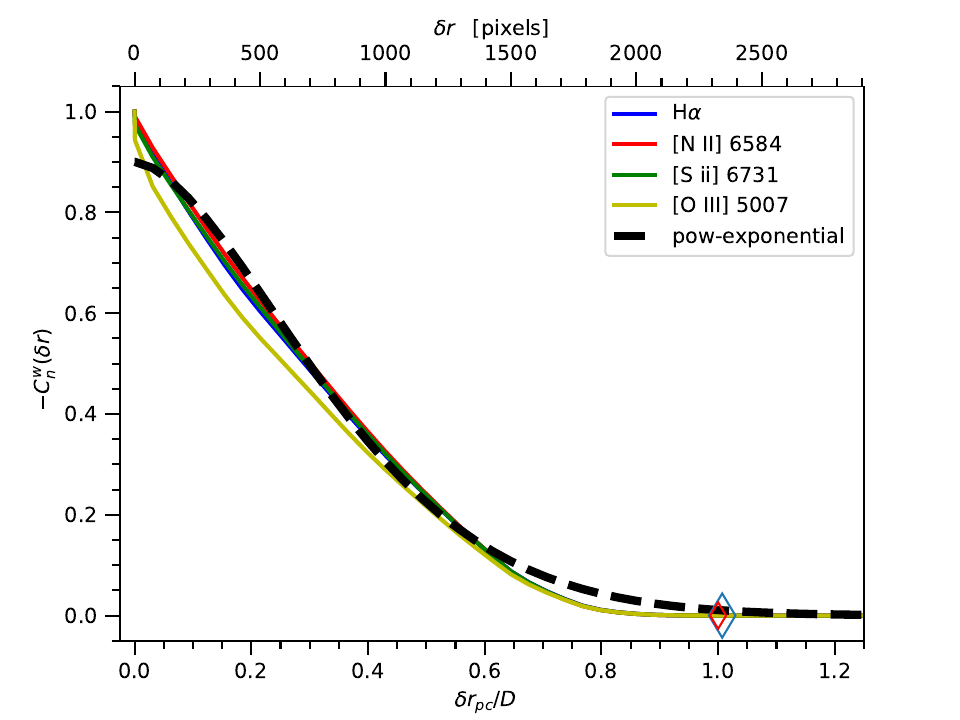}

	\caption{Normalised second-order correlation functions  $C_{\rm n}^{\rm w}(\delta r)$  for the H$\alpha$, [N II] 6584, [S II] 6731 and [O III] 5007 LOS centroid velocity maps. With exception of the one corresponding to the [O III] 5007 line, all the $C_{\rm n}^{\rm w}(\delta r)$ coincide very closely/tightly. Since in turn, the higher-order binomially weighted correlations $\mathcal{C}_{p,{\rm n}}^{\rm w}(\delta r)$ almost coincide with their respective $C_{\rm n}^{\rm w}(\delta r)$. i.e. for each spectral line, a single universal model  may be proposed for all the correlation functions corresponding the  H$\alpha$. [N II] 6584 and [S II] 6731  MUSE LOS centroid velocity maps of the Huygens region. Left panel: Best fitting  simple decaying exponential to the circular correlation function. Right Panel: Plot showing how well  model$_1$, fits the circular correlation function. The label used for model$_1$ is "pow-exponential". }
	\label{fig:figB1}
\end{figure*}

\begin{figure}
	\includegraphics[width=0.99\columnwidth]{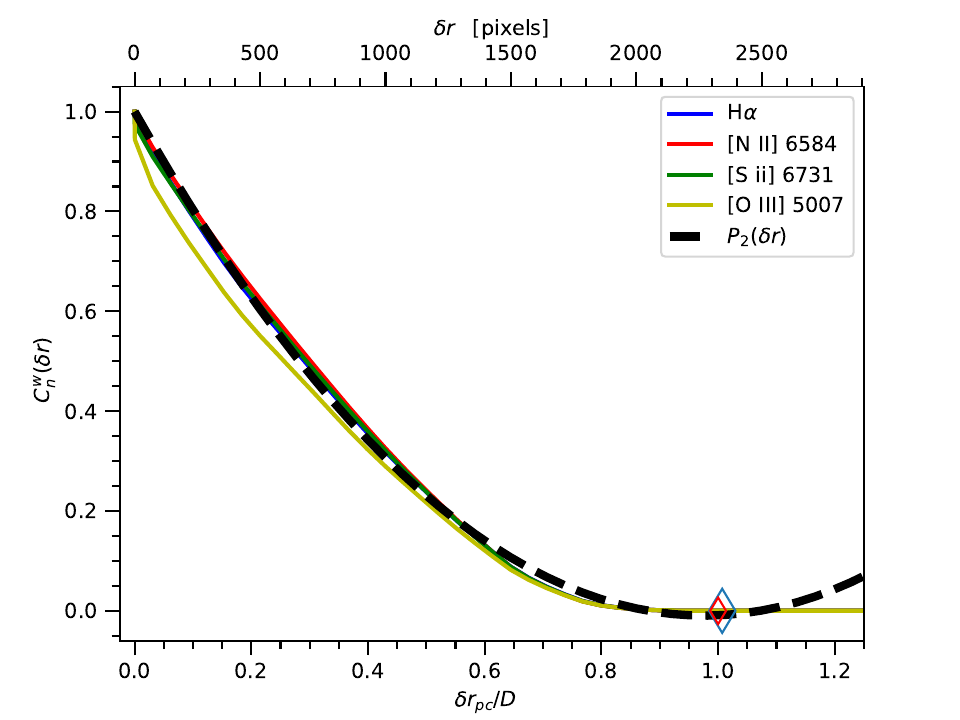}

	\caption{Normalised second-order correlation functions  $C_{\rm n}^{\rm w}(\delta r)$  for the H$\alpha$, [N II] 6584, [S II] 6731 and [O III] 5007 LOS centroid velocity maps. With exception of the one corresponding to the [O III] 5007 line, all the $C_{\rm n}^{\rm w}(\delta r)$ coincide very closely/tightly. Since in turn, the higher-order binomially weighted correlations $\mathcal{C}_{p,{\rm n}}^{\rm w}(\delta r)$ almost coincide with their respective $C_{\rm n}^{\rm w}(\delta r)$. i.e. for each spectral line, a single universal model  may be proposed for all the correlation functions corresponding the  H$\alpha$. [N II] 6584 and [S II] 6731  MUSE LOS centroid velocity maps of the Huygens region.  }
	\label{fig:figB2}
\end{figure}

\noindent where a value of $m$  really very close to the value of 5/3 adjusts well to the correlation functions. In Figure~\ref{fig:fig3} we show how well a simple decaying exponential function and the model $C_{\rm n,model_1}(\delta r;D)$  approximate the correlation functions. The value $m=5/3$ differs from the values found by \cite{Garcia-Vazquez2023} for nine compact and giant nebulae: they  found that their correlation model adjust well for values of $m$ in general much less than the value of 5/3 that we found (see their table 3), with the model $m=1$ (a pure base 2 exponential function) adjusting well their structure function for the case of homogeneous fluctuations.

From what we have  learnt from the previous  model, we take as a basis the exponential function to propose another model that will satisfy our modelling requirements. The exponential function just adjust mildly well to the correlation functions, see Figure~\ref{fig:fig3}(a). However, if we expand a decaying exponential in series up to second-order we obtain $1-A'\delta r+B'\delta r^2+O(\delta r^3)$ with $A'$ and $B'$ positive, which seems a promising model because of the form of equation (\ref{eq:eqnormS2}) and because it has a linear term in $\delta r$ which may be related to Burgers turbulence. So, our second model is

\begin{equation}
	C_{\rm model_2}^{\rm w}(\delta r)= 1-A\delta r+B\delta r^2. 	
\end{equation}

\noindent We present how well this second model adjust to the correlation functions in Figure~\ref{fig:fig5}. One can see that this model has better accuracy than the previous in the interval [0,1]. The first term in  $C_{\rm model_2}^{\rm w}(\delta r)$ may be set to 1 because according to equation (\ref{eq:eqnormS2}) we have that 

\begin{equation}
	C_{\rm n}^{\rm w}(\delta r)= 1 - S_{2,{\rm n}}^{w}(\delta r). \label{eq:eqCpar}
\end{equation}

Thus, both because the previous fact and the choice for our model $C_{\rm model_2}^{\rm w}$, we have that

\begin{equation}
	S_{2,{\rm n},model_2}^{w}(\delta r) = A\delta r - B\delta r^2;	 \label{eq:eqS2par2}
\end{equation}

\noindent where $A \approxeq 2$ and $B\approxeq 1$ according to the regression that we performed to fit the second order polynomials to the circular correlation functions corresponding to the H$\alpha$, [N II] 6584 and [S II] 6731 LOS centroid velocity maps. Notice that the higher-order transverse structure function will have similar expressions to that in Eq.. (\ref{eq:eqS2par}). The first term in the previous equation coincides with the power-law characteristic with Burgers turbulence, i,e. we have an exponent $\alpha_{\rm B}=1$. However, we need to find a physical interpretation for the quadratic term, we will do this in the next section.

Similarly, for the decaying powered exponential we have that 

\begin{equation}
	S_{2,{\rm n, model_1}}^{w}(\delta r) = 1- a\exp[(-\delta r/\delta r_0)^m].	 \label{eq:eqS2par1}
\end{equation}

\section{The decaying exponential with powered argument model as a model of Kolmogorov-Burgers multiplicative noise} \label{sec:secB}

We will analyse very briefly the possible physical meaning of $C_{\rm n, model1}^{\rm w}(\delta r)$. Notice that the value of the exponent $m$ of the argument of the value of the exponential coincides with the value of the  Kolmogorov exponent  $\alpha_K=5/3$  plus 1, i.e $m=\alpha_{\rm K}+1=5/3$. A series expansion up to fourth-order of $C_{\rm m. model_1}^{\rm w}(\delta r)$ when $m=5/3$, yields $1-a\delta r^{5/3} + b \delta r^{10/3}+O(\delta r^5)$ with both $a$  and $b$ positive constants that depend on $r_0$. The previous series expansion can be written as $1-a\delta r \delta r^{2/3} + b  (\delta r r^{2/3})^2+O(\delta r^5)$; which explicitly shows the products of a Burgers turbulence power-law with a Kolmogorov turbulence power-law. This might be important since from equation (\ref{eq:eqnormSp}) the term  $a\delta r \delta r^{2/3} + b (\delta r r^{2/3})^2$ might be interpreted as the functional form for second-order and higher-order structure functions (since they almost coincide up to multiplicative factors). Additionally, after doing some bibliographic research, we found that this, our first proposed  functional form for the correlation function $C_{\rm  n, model_1}^{\rm w}(\delta r)$, has been used previously in the study of propagation of light in a turbulent medium/atmosphere, see \citet{Wandzura1981}. Nonetheless, the approximation identical to  $C_{\rm  n, model_1}^{\rm w}(\delta r)$ was done for the correlation function for the optical field not a velocity field. However, are we not obtaining the LOS centroid velocity field from spectral lines (which are indeed proportional to  the modulus of the optical field function, which is interesting from the theoretical and observational points of view) after all?\footnote{i.e. in this case we are finding that the correlation  $C_{\rm  n, model_1}^{\rm w}(\delta r)$ applies for the LOS centroid of the modulus of the optical field not for the optical field} Furthermore, a promising characteristic of  $C_{\rm  n, model_1}^{\rm w}(\delta r)$ is that its mathematically expansion in series contains the multiplication of the Kolmogorov power-law with  the Burgers power law as if they behave as \emph{multiplicative noise to each other}. A further explanation of the previous "multiplicative-noise effect" is as follows: if a field has initially a Kolmogorov-like turbulence configuration and suddenly shocks appear to change the configuration, lets say in a somewhat isolated manner, the shock-like turbulence would act as noise affecting the Kolmogorov-like hydrodynamical turbulence. Conversely if we have initially a shock-dominated turbulence and suddenly it starts to relax in a way that  Kolmogorov-like turbulence develops, the Kolmogorov-like turbulence would behave as noise affecting the shock-dominated turbulence. In the intermediate case, where  both processes are perfectly entangled/interacting, both processes will appear as multiplicative noise to each other since the forcing due to the shocks would depend on the meso-scale hydrodynamics of the pre-shock configuration, a situation like the previous one is known to produce multiplicative noise due to the forcing dependence on the non-forced state (if one models the interaction as an stochastic processes), i.e. the shocks are not infinitely strong and the non-shocked medium is not infinitely passive (it might indeed be already turbulent and with large velocities), thus they interact and the shocks generate multiplicative noise. Similar arguments apply if we have an initially shock-dominated turbulent configuration that relaxes to a Kolmogorov-like turbulence configuration.

Although we could develop further on the physical interpretation of this model because of the particular reason that the Kolmogorov exponent $\alpha_K$  and the Burgers exponent $\alpha_{\rm B}$ \emph{might} be involved, we will let this case aside, because, first, this type of models has been already explored by \citet{Garcia-Vazquez2023}; our contribution with respect to this type of models would be that  $C_{\rm  n, model_1}^{\rm w}(\delta r)$ adjust well to the correlation functions $\mathcal{C}_{p,{\rm n}}^{\rm w}(\delta r)$ (and thus the structure functions) that we found for the MUSE LOS centroid velocity maps  corresponding to the H$\alpha$, [N II] 6584 and [S II] 6731 spectral lines when $m=5/3$ which \emph{might} be expressed as  $m=\alpha_{\rm K}+\alpha_{\rm B}=2/3+1=5/3$. However, in this case one has to assume/conclude that the Kolmogorov turbulence and the Burgers turbulence act as multiplicative noise to each other. However, we remark the fact that $C_{\rm model_1}^{\rm w\rm }(\delta r)$ with $m=5/3$ adjust very well the correlation functions  that we found and would also explain why (if the mutual multiplicative noise hypothesis is accepted)  the exponents for the inferred inertial ranges of  our calculated structure functions coincide well enough with the exponents found by \citet{Boldyrev2002} for the second-order structure function in his hybrid Kolmogorov-Burgers model, $\alpha_{\rm Bol}=$0.74--0.76, particularly for the H$\alpha$ line.

Thus, as for the Huygens region, we have found that both Kolmogorov and Burger turbulence are present in the MWISP sample, affecting each other as multiplicative noise. This conclusion was found in an independent manner of what we found in Paper I and II. Both the analytical and numerical approaches are different as well as the data. What remains unchanged is that the Burgers exponent  and an exponent close to $0.74-0.76$ for the $p=2$ plot in Figure \ref{fig:fig2} is found, that is close to the exponent of hybrid Kolmogorov-Burgers turbulence is found, see \citet{Boldyrev2002}. This independent modelling supports our hypothesis that hybrid Kolmogorov-turbulence is present also in molecular clouds. 

The fundamental difference between our results in Paper II and the current analysis of the MWISP sample is that for the MWISP sample we really found a non-entangled presence of Kolmogorov-Burger turbulence where the sum of the exponents of each one sum directly because of their interaction as direct multiplicative noise. Otherwise, in the MUSE maps we found hybrid Kolmogorov Burgers turbulence where their indices are entangled and are only revealed by the series expansion of powered exponential with m=5/3. For the MWISP sample we found this hybrid turbulence with exponent close to $a_2\approx0.76$, see \citet{Boldyrev2002}, interacting with pure Burgers turbulence since the exponent of the second-order structure that we found for the MWISP sample is $a_2=1.7782=1+0.7782$, where the first term, 1, is the index for Burgers turbulence and 0.7782 is the index of hybrid Kolmogorov Burgers turbulence, so, it seems, there is a distinct type of multiplicative noise interaction between both types of turbulence  in molecular clouds and H II regions.

\end{appendix}

\bsp	
\label{lastpage}
\end{document}